\documentclass[twocolumn,trackchanges,]{aastex701}

\usepackage{amsmath} 

\begin{document}

\title{Is the Simplest Hierarchical Scenario Sufficient? A Test with GWTC-5.0}

\author[0000-0001-9626-9319]{Yuan-Zhu Wang}
\email[show]{vamdrew@zjut.edu.cn}
\affiliation{Institute for Theoretical Physics and Cosmology, Zhejiang University of Technology, Hangzhou, 310032, People's Republic of China}

\author[0000-0001-5087-9613]{Yin-Jie Li}
\email{liyinjie@pmo.ac.cn}
\affiliation{Key Laboratory of Dark Matter and Space Astronomy, Purple Mountain Observatory, Chinese Academy of Sciences, Nanjing 210023, People's Republic of China}

\author[0000-0003-3646-9356]{Wenyu Xin}
\email{wyxin@imu.edu.cn}
\affiliation{Institute of Astronomy and Physics, Inner Mongolia University, Hohhot 010021, People’s Republic of China}

\author[0000-0002-2956-8367]{Ying Qin}
\email{yingqin@ahnu.edu.cn}
\affiliation{Department of Physics, Anhui Normal University, Wuhu, Anhui, 241002, China}

\author[0000-0002-8445-4397]{Jorick S. Vink}
\email{Jorick.Vink@Armagh.ac.uk}
\affiliation{Armagh Observatory and Planetarium}

\begin{abstract}

Recent studies have increasingly revealed that the binary black hole (BBH) population comprises subpopulations with distinct spin properties, with hierarchical mergers invoked to explain rapidly spinning black holes. The simplest hierarchical scenario is the canonical $(2+1)$G channel, in which a second-generation (2G) remnant---predicted to have spin $\chi\sim0.7$ with small scatter and mass ratio $q\sim0.5$---merges with a first-generation (1G) companion. Using GWTC-5.0, we construct joint mass-spin-redshift models and perform Bayesian model comparison to test whether this canonical picture fully explains the data. We find several tensions hint at additional complexity: (i) a mass-ratio distribution whose mass-dependent evolution exhibits transition mass scales inconsistent with those inferred from the spin distribution, indicating that mass and spin may be governed by distinct physical mechanisms; (ii) evidence for rapidly spinning \textit{secondary} black holes (a Bayes factor of $\mathcal{B}=16$); (iii) a ``maximum mass" of 1G black holes significantly lower than the total population, incompatible with $(2+1)$G assembly; and (iv) an unconstrained width of the high-spin distribution which could be inconsistent with the narrowly peaked 2G remnant prediction. We also find that GW231123\_135430 has great impact on these  tensions, and there could be an additional sub-population with low mass ratio and low component spins.

\end{abstract}


\section{Introduction}\label{sec:intro}

With the release of the fifth Gravitational-Wave Transient Catalog (GWTC-5.0)\citep{2026arXiv260527225T}, the LIGO-Virgo-KAGRA (LVK) collaboration has now cataloged about 290 compact binary mergers, enabling increasingly detailed studies of their formation channels and evolutionary pathways. The origin of these coalescing binaries remains one of the most debated questions, with two broad classes of formation scenarios widely considered: isolated binary evolution in the field, and dynamical assembly in dense stellar environments such as globular clusters, nuclear star clusters, and active galactic nucleus (AGN) disks (see \citet{2020FrASS...7...38M, 2022LRR....25....1M, 2021NatAs...5..749G} for reviews).

While large uncertainties governing stellar interiors, binary interactions, and core-collapse supernovae obscures the predictions of the binary evolution theories \citep{2022ApJ...925...69B,2022PhR...955....1M}, dynamical scenarios introduce some key features that are relatively easier to be identified \citep{2021NatAs...5..749G}. In dynamical environments, the simplest and most widely discussed hierarchical channel the $(2+1)$G channel, in which a second-generation (2G) remnant merges with a first-generation (1G) BH formed directly from stellar collapse. The 2G remnant carries a dimensionless spin magnitude tightly clustered around $\chi\sim0.7$, inherited from the orbital angular momentum of its progenitor merger, with small intrinsic scatter \citep{2017PhRvD..95l4046G}; and the mass ratio of the $(2+1)$G binary is expected to peak near $q\sim0.5$ \citep{2020ApJS..247...48K}. \citet{2016PhRvD..93h4029R} also pointed out that the mass ratios of $(1+1)$G mergers (parents of hierarchical mergers) pile up near unit in globular clusters due to binary-single and binary-binary interactions.

Growing evidences from GW data have pointed to the presence of hierarchical mergers. These include (but not limited to) the existence of BHs in the ``mass gap" as predicted by the pair-instability supernovae \citep{2020PhRvL.125j1102A,2025ApJ...993L..25A,2026arXiv260527226T} (see also \cite{2021ApJ...913...42W,2021ApJ...916L..16B,2026Natur.652..874T,2026ApJ...998L..20R} for arguments about the presence of mass gap in mass distributions), sub-populations with high spins or wider effective inspiral spin‌ distribution as well as their dominations at high component/primary masses \citep{2022ApJ...941L..39W,2024PhRvL.133e1401L,2026NatAs.tmp..111A,2025arXiv250909123A,2026PhRvL.137b1403B}, the correlations among mass-spin-redshift distributions \citep{2024ApJ...975...54G}, and a sub-population with mass ratio $\sim 0.5$ at high primary masses\citep{2026PhRvL.137b1403B}. 

These findings establish that hierarchical mergers contribute to the observed population, and previous studies pointed out that the two component models can already well-explain the data \citep{2026ApJ...999L..30V, 2026PhRvL.137b1404P}, while some find clues for more sub-populations (e.g., \cite{2026PhRvL.137b1403B,2026arXiv260722011G,2026arXiv260728622R}) with recent catalogs. Guided by Occam's razor, we therefore ask: is the canonical $(2+1)$G channel, combined with a first-generation $(1+1)$G sub-population, sufficient to explain all current observed population properties? Starting with this question, in this study we perform a series of test on whether the combination of \textit{one} sub-population from hierarchical channel and \textit{one} sub-population of first generation mergers capable of explaining the GWTC-5.0 data. We particular focus on testing the simplest $(2+1)$G channel, in which only the primary black hole was the remnant of previous mergers, within hierarchical scenarios. We carry out the study by constructing a suite of phenomenological models that jointly describe the mass, spin, and redshift distributions, and compare their inferred results with theoretical predictions. We also perform model comparisons to assess whether the data require more complex components. 

This paper is organized as follows. In Sec.\ref{sec:models}, we describe the astrophysical motivations for our models and detail the population models used in this analysis. Sec.\ref{sec:testing} presents our results, organized around the four challenges to the $(2+1)$G scenario. We summarize our findings and discuss their astrophysical implications in Sec.\ref{sec:summary}. Technical details of the hierarchical Bayesian inference framework and additional model variants are provided in the Appendices.

\section{Astrophysical Concerns and Population Models}\label{sec:models}

We aim to construct a suite of phenomenological models that can describe key features related to hierarchical merger scenarios. All models describe the joint distribution of parameters $(m_1,q,\chi_1,\chi_2,\cos\theta_1,\cos\theta_2,z)$ for the BBH systems, and have an equivalent form of:
\begin{equation}
\begin{aligned}
\pi(\vec{\theta})=
\mathrm{P}(m_1)\sum_{k}^{} [\mathcal{F}_{k}(m_1) \times \\\mathrm{P}_{k}(q,\chi_1,\chi_2,\cos\theta_1,\cos\theta_2,z|m_1)],
\label{eq:common}
\end{aligned}
\end{equation}
where $\mathcal{F}_{k}$ is the fraction for sub-population $k$ depending on the primary mass. We use identical $\mathrm{P}(m_1)$ and assume all sub-populations follow the same redshift evolution ($\mathrm{P(z)}$) across the models\footnote{The $\mathrm{P}(m_1)$ consist of a broken power-law component and two Gaussian peak components, and $\mathrm{P(z)}$ is constructed based on a merger rate $R \propto R_0(1+z)^\gamma$. These are consistent with the corresponding parts of the \textsc{Default BBH} model in \citet{2026arXiv260527226T}}. Within each sub-population, we further assume that the distributions of $q$, $\chi_1$, $\chi_2$, $\cos\theta_1$, and $\cos\theta_2$ are independent. Our baseline model consists of two sub-populations that only differ in their spin distributions, with sub-population ``L" contains two slowly spinning BHs and with sub-population ``H" contains a fast spinning primary and a slowly spinning secondary. With these considerations, Eq.(\ref{eq:common}) can be recast as:
\begin{equation}
\begin{aligned}
    \pi(\vec{\theta}) = {\rm P}(m_1){\rm SPL}(q\mid m_1){\rm P}(z){\mathcal N}_{\rm a}^{\rm L}(\chi_2){\mathcal N}_{\rm ct}^{\rm L}(\cos \theta_2) \\ \times\sum_{k\in\{{\rm L,H}\}}\mathcal{F}_k {\rm P}_k(\chi_1,\cos \theta_1),
\end{aligned}
\end{equation}
where ${\rm SPL}(q\mid m_1)$ is a power-law distribution with smoothed tail \citep{2026arXiv260527226T}; ${\mathcal N}_{\rm a}^{\rm L}(\chi_i\mid \mu_{\rm a}^{\rm L},\sigma_{\rm a}^{\rm L})$ is a normal distribution truncated at $[0,1]$;  ${\mathcal N}_{\rm ct}^{\rm L}(\cos \theta_i\mid \mu_{\rm ct}^{\rm L},\sigma_{\rm ct}^{\rm L})$ is a normal distribution truncated at $[-1,1]$, and
\begin{equation}
\begin{cases}
      {\rm P}_{\rm I}(\chi_i,\cos \theta_i)=\mathcal{N}_{\rm a}^{\rm L}(\chi_i)\mathcal{N}_{\rm ct}^{\rm L}(\cos \theta_i), \\
      {\rm P}_{\rm II}(\chi_i,\cos \theta_i)=\mathcal{N}_{\rm a}^{\rm H}(\chi_i)\mathcal{N}_{\rm ct}^{\rm H}(\cos \theta_i),
\end{cases}
\label{eq:P_kA}
\end{equation}
where ${\mathcal N}_{\rm a}^{\rm H}(\chi_i\mid \mu_{\rm a}^{\rm H},\sigma_{\rm a}^{\rm H})$ and ${\mathcal N}_{\rm ct}^{\rm H}(\cos \theta_i\mid \mu_{\rm ct}^{\rm H},\sigma_{\rm ct}^{\rm H})$ are similar to ${\mathcal N}_{\rm a}^{\rm L}$ and ${\mathcal N}_{\rm ct}^{\rm L}$ but with different hyper-parameters. Inspired by the investigations on the mass dependencies of $\chi_{\rm eff}$ \citep{2025arXiv251105316T,2026arXiv260527226T}, we use a piecewise function to describe $\mathcal{F}_{\rm H}$ in the baseline model:
\begin{equation}
\mathcal{F}_{\rm H} ( m_1) = 
\begin{cases}
0, & m_1 < m_{\rm t1},\\
f_{1}^{\rm 2nd}, & m_{\rm t1} \le m_1 < m_{\rm t2},\\
0, & m_{\rm t2} \le m_1 < m_{\rm t3},\\
f_{1}^{\rm 4th}, & m_{\rm t3} \le m_1,
\end{cases}
\end{equation}
and we let $\mathcal{F}_{\rm L} = 1-\mathcal{F}_{\rm H}$. Hereafter, we will refer to this baseline model as the $\chi_1$ \textsc{Transitions} model. 

If the transitions of spin distribution indeed reflect the change of dominant formation channel, the mass ratio distribution could also transition correspondingly. With such consideration, we propose the $\chi_1$-$q$ \textsc{Transitions A} model, which is written as:
\begin{equation}
\begin{aligned}
    \pi(\vec{\theta}) = {\rm P}(m_1){\rm P}(z){\mathcal N}_{\rm a}^{\rm L}(\chi_2){\mathcal N}_{\rm ct}^{\rm L}(\cos \theta_2)\\
    \times \sum_{k\in\{{\rm L,H}\}}\mathcal{F}_k {\rm P}_k(q,\chi_1,\cos \theta_1),
\end{aligned}
\end{equation}
in which the two sub-population have distinct mass ratio distributions:
\begin{equation}
\begin{cases}
      {\rm P}_{\rm L}(q,\chi_1,\cos \theta_1)=\mathcal{N}_{\rm q}^{\rm L}(q)\mathcal{N}_{\rm a}^{\rm L}(\chi_1)\mathcal{N}_{\rm ct}^{\rm L}(\cos \theta_1), \\
      {\rm P}_{\rm H}(q,\chi_1,\cos \theta_1)=\mathcal{N}_{\rm q}^{\rm H}(q)\mathcal{N}_{\rm a}^{\rm H}(\chi_1)\mathcal{N}_{\rm ct}^{\rm H}(\cos \theta_1),
\end{cases}
\end{equation}
where $\mathcal{N}_{\rm q}^{\rm L}(q\mid \mu_{\rm q}^{\rm L},\sigma_{\rm q}^{\rm L}))$ and $\mathcal{N}_{\rm q}^{\rm H}(q\mid \mu_{\rm q}^{\rm H},\sigma_{\rm q}^{\rm H}))$ are two different normal distributions truncate at $[0,1]$. We also consider a $\chi_1$-$q$ \textsc{Transitions B} model, in which an independent Gaussian component is added to the $q$ distribution in the $m_{\rm t,2}<m_1<m_{\rm t,3}$ interval the for reasons discussed in the next section:
\vspace{0.5cm}
\begin{widetext}
\begin{equation}
{\rm P}_{\rm L}(q,\chi_1,\cos \theta_1)=
\begin{cases}
    [(1-\eta)\mathcal{N}_{\rm q}^{\rm L}(q)+\eta\mathcal{N}_{\rm q}^{\rm ex}(q)]\mathcal{N}_{\rm a}^{\rm L}(\chi_1)\mathcal{N}_{\rm ct}^{\rm L}(\cos \theta_1), & m_{\rm t2} \le m_1 < m_{\rm t3}\\
    \mathcal{N}_{\rm q}^{\rm L}(q)\mathcal{N}_{\rm a}^{\rm L}(\chi_1)\mathcal{N}_{\rm ct}^{\rm L}(\cos \theta_1), & \mathrm{others}. \\
\end{cases}
\end{equation}
\end{widetext}
Note that in the $\chi_1$-$q$ \textsc{Transitions B} model, the added Gaussian component can be interpreted either as a supplement to the shape of the $q$ distribution in the third interval, or as the addition of a new population whose spin distribution is similar to that of subpopulation ``L".

To test whether there are fast spinning secondary BHs in the population level, we introduce the $\chi_{12}$ \textsc{Transitions A} model and the $\chi_{12}$ \textsc{Transitions B} model. The $\chi_{12}$ \textsc{Transitions A} model represents a case in which the secondary spin distribution is also related to $m_1$ and is defined as:
\begin{equation}
\begin{aligned}
\pi(\vec{\theta}) = {\rm P}(m_1){\rm P}(q\mid m_1){\rm P}(z)\prod_{i=1}^{2}\times \\ \sum_{k\in\{{\rm L,H}\}}\mathcal{F'}_{i,k}(m_1){\rm P}_k(\chi_i,\cos \theta_i),
\end{aligned}
\end{equation}
where ${\rm P}_k(\chi_i,\cos \theta_i)$ has been defined in E.q.(\ref{eq:P_kA}), and
\begin{equation}
\mathcal{F'}_{i,{\rm H}} ( m_j) = 
\begin{cases}
0, & m_j < m_{\rm t1},\\
f_{i,j}^{\rm 2nd}, & m_{\rm t1} \le m_j < m_{\rm t2},\\
0, & m_{\rm t2} \le m_j < m_{\rm t3},\\
f_{i,j}^{\rm 4th}, & m_{\rm t3} \le m_j,
\end{cases}
\end{equation}
where the subscript $i$ represents which component BH is being described, and $j$ denotes which component mass that the spin distribution is correlated. Note that in this model there are four sub-classes of BBHs, representing $(1+1)G$, $(2+1)G$, $(1+2)G$, and $(2+2)G$ mergers in the context of hierarchical scenario. Their branch ratios are $\mathcal{F'}_{\rm 1,L}\mathcal{F'}_{\rm 2,L}$, $\mathcal{F'}_{\rm 1,H}\mathcal{F'}_{\rm 2,L}$, $\mathcal{F'}_{\rm 1,L}\mathcal{F'}_{\rm 2,H}$, and $\mathcal{F'}_{\rm 1,H}\mathcal{F'}_{\rm 2,H}$ respectively. We also test the \textsc{Transitions B} model, in which the secondary spin distribution is related to $m_2$ rather than $m_1$:
\begin{equation}
\begin{aligned}
\pi(\vec{\theta}) = {\rm P}(m_1){\rm P}(q\mid m_1){\rm P}(z)\prod_{i=1}^{2} \times \\\sum_{k\in\{{\rm L,H}\}}\mathcal{F'}_{i,k}(m_i){\rm P}_k(\chi_i,\cos \theta_i).
\end{aligned}
\end{equation}

To maintain consistency with other models, we use ``$f_{1}^{\rm 2nd}$" and  ``$f_{1}^{\rm 4th}$" to denote ``$f_{1,1}^{\rm 2nd}$" and ``$f_{1,1}^{\rm 2nd}$" in Table~\ref{tab:ana_priors} and Figure~\ref{fig:share}. The constraints derived from the above model comparisons constitute the core of our analysis, and the priors for the hyper-parameters are summarized in Appendix.\ref{sec:APP_B}.

\section{Testing the Canonical Hierarchical Channel}\label{sec:testing}

In this section, we test whether the canonical $(2+1)$G channel, combined with a $(1+1)$G sub-population, is sufficient to describe the GWTC-5.0 population. We organize the results around the supports and four tensions to this interpretation.

\subsection{The Supports}
We infer transition masses of $m_{\rm t1} =  13.11 ^{+ 3.14 }_{- 1.8 }\ {\rm M_\odot}$, $m_{\rm t2} =  20.37 ^{+ 6.96 }_{- 2.59 }\ {\rm M_\odot}$, and $m_{\rm t3} =  43.78 ^{+ 7.68 }_{- 6.26 }\ {\rm M_\odot}$ for the $\chi_{1}$ \textsc{Transitions} model. These are in good agreement with the transitions inferred using $\chi_\mathrm{eff}$ \citep{2025arXiv251105316T,2026arXiv260527226T}. The mean of the Gaussian distribution is constrained to be $\mu^{\rm H}_{a} = 0.78^{+0.17}_{-0.37}$ for the high spin magnitude component. Using the $\chi_1$-$q$ \textsc{Transitions A} model, we also inferred that for systems with with high $\chi_1$, the mean value of mass ratio distribution is $\mu_{\rm q}^{\rm L} =  0.54 ^{+ 0.33 }_{- 0.39 }$. The above results fit a physical picture that the $(2+1)\mathrm{G}$ BBHs with $\chi_1 \sim 0.7$ and $q \sim 0.5$ dominate the overall population after the lower edge of pair-instability mass gap at $\gtrsim 45\ \mathrm{M_\odot}$, as already been suggested in many previous studies (e.g., \citet{2022ApJ...941L..39W,2024PhRvL.133e1401L,2026NatAs.tmp..111A,2025arXiv250909123A}). However, as we demonstrate below, several inconsistencies emerge between the data and the canonical $(2+1)$G channel.

\subsection{The Paring Problem}

If black holes were born with small natal spins and repeat mergers is the only reason for the high spins of primary black holes, we expect that the mass dependency of $q$ distribution is consistent with that of the $\chi_1$ distribution. With the $\chi_1$-$q$ \textsc{Transitions A} model, we derive $m_{\rm t1} =  12.62 ^{+ 4.13 }_{- 1.54}\ {\rm M_\odot}$ and $m_{\rm t3} =  43.46 ^{+ 8.2 }_{- 4.93 }\ {\rm M_\odot}$, which are in good agreement with the results for the $\chi_1$ \textsc{Transitions} model. However, there is a significant shift for the posterior of the second transition mass: $m_{\rm t2} =  27.8 ^{+ 3.55 }_{- 7.64 }\ {\rm M_\odot}$. As described in Sec.\ref{sec:models}, the $\chi_{1}$ \textsc{Transitions} model constraints the transition masses based on the information from the evolution of primary spins along $m_1$, while the $\chi_1$-$q$ \textsc{Transitions A} model constraints the transition masses with the information from both evolutions of primary spins and mass ratios. To further investigate how the evolution of $\chi_1$ is different from that of $q$ along the primary mass, we also use two flexible models that allow $\chi_1$ and $q$ distributions change with $m_1$ more smoothly (see Appendix.\ref{sec:APP_B} for details). We find that their constraints ‌corroborate the results with the parametric models. 

\begin{figure*}[ht!]
\centering 
\includegraphics[width=1\linewidth]{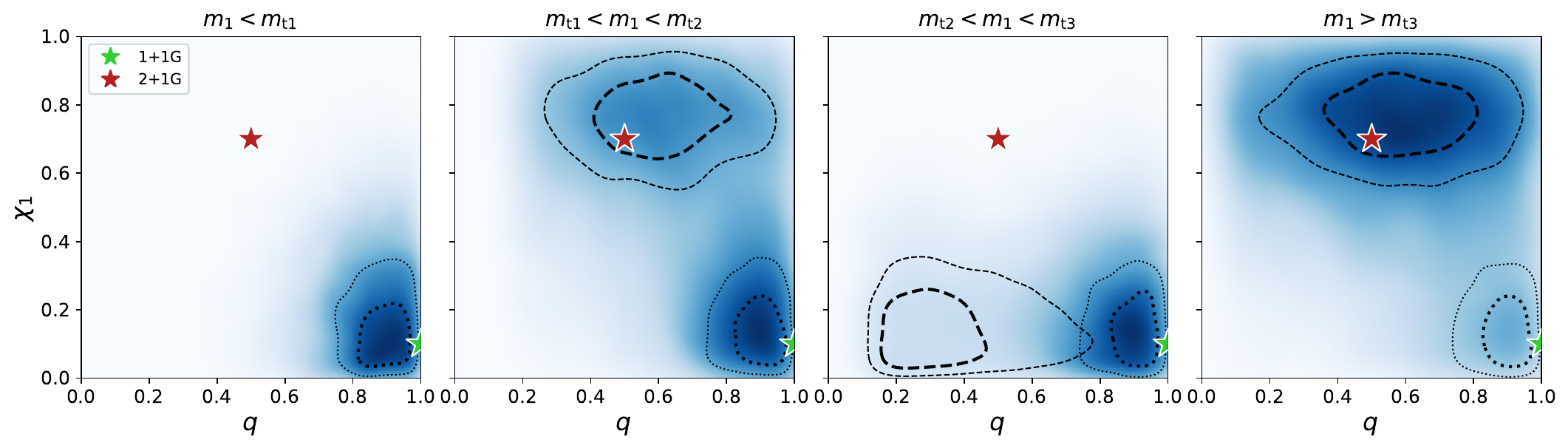}
\caption{Comparing the predictions of the simplest hierarchical scenario with the inferred $(\chi_1,q)$ distribution for the $\chi_1$-$q$ \textsc{Transitions B} model in the four primary mass channels divided by three transition masses. The firebrick star and lime-green star marks the typical clustering center of $(2+1)$G mergers and $(1+1)$G mergers in dynamical environments. The depth of color represents the probability densities; the thick and thin dashed/dotted circles mark the $20\%$ and $50\%$ highest credible regions respectively for different sub-populations. \label{fig:test_regions}}
\end{figure*}

\begin{figure*}[ht!]
\centering 
\includegraphics[width=0.5\linewidth]{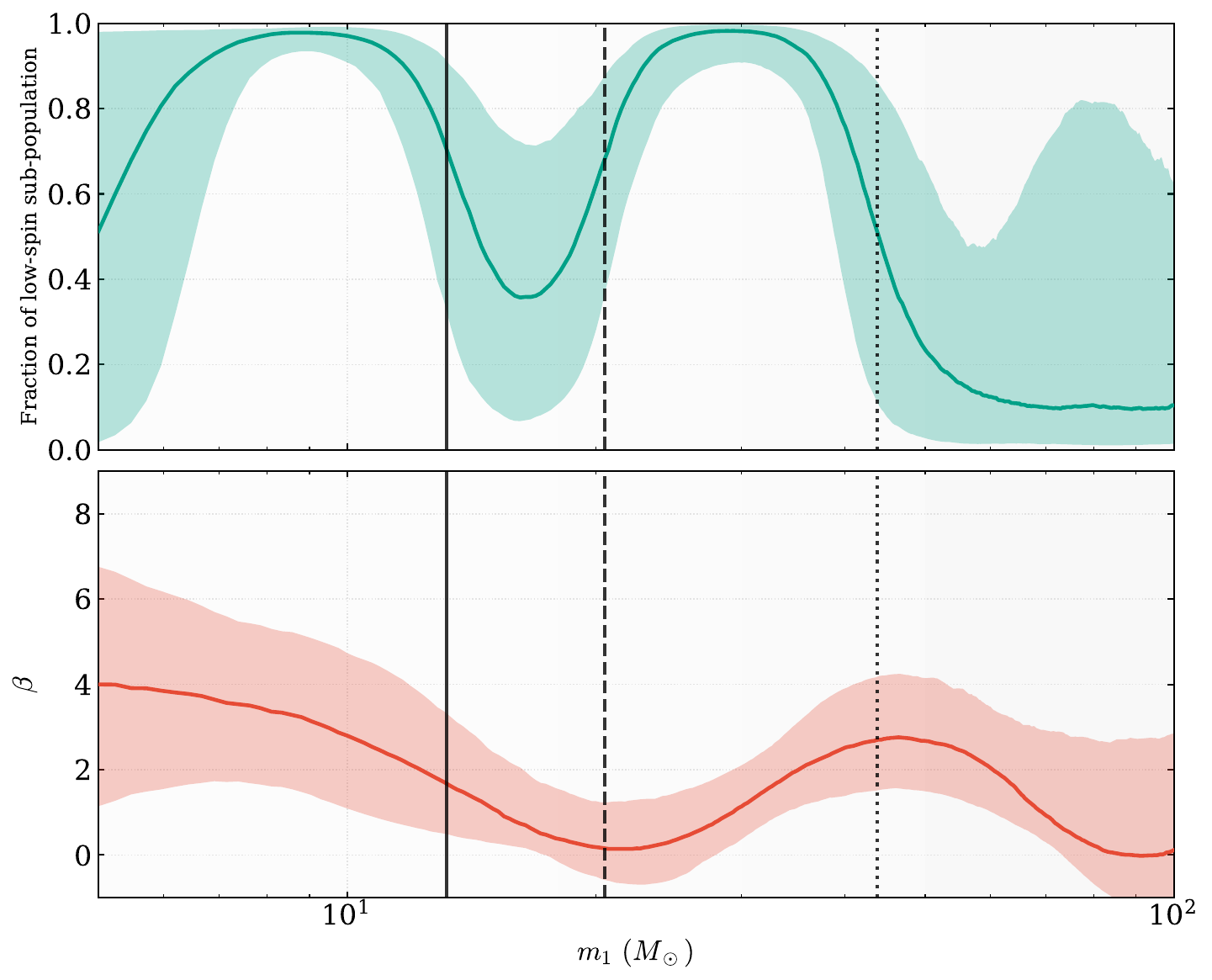}
\caption{The green shade region shows the change of fraction for the low-spin sub-population along $m_1$ as described in Appendix B. The red shaded region represents the constraints of $\beta$ assuming $p(m_2\,|\,m_1)\propto m_2^{\beta(m_1)}$;  The vertical solid, dashed, and dotted lines are the inferred medians of the three transition masses inferred with the $\chi_{1}$ \textsc{Transitions} model.  \label{fig:beta_r1_m1}}
\end{figure*}

As demonstrated in Figure \ref{fig:beta_r1_m1}, the crests and ‌troughs for the $q$ evolution trend does not match that of the $\chi_1$ evolution trend. One outstanding feature is that the $m_1$ interval of $\sim 30\, {\rm M}_\odot$ - $44\, {\rm M}_\odot$ is dominated by BBHs with small $\chi_1$, while the paring index, $\beta$, changes from $\sim 0$ to $\sim 3$. To capture this main discrepancy, we use the $\chi_1$-$q$ \textsc{Transitions B} model as described in Sec.\ref{sec:models} to redo the inference. We find that after introducing the additional Gaussian component, the constraint for the second transition mass becomes $m_{\rm t2} =  21.4 ^{+ 5.89 }_{- 2.94 }\ {\rm M_\odot}$, which is consistent with the result for the $\chi_1$ \textsc{Transitions} model. The inferred joint distributions for the four channels divided by the transition masses in the $\chi_1$-$q$ plane are shown in Figure \ref{fig:test_regions}. We also compare the conventional theoretical predictions of first and second generation mergers in the dynamical environment \citep{2020ApJS..247...48K} with the inferred results. The results for the $\chi_1$-$q$ \textsc{Transitions B} model match the predictions perfectly, except for the low $\chi_1$ and low $q$ component in the $m_{\rm t2}<m_1<m_{\rm t2}$ channel. We further check for the necessity of introducing such component, by computing the Bayes factor between the $\chi_1$-$q$ \textsc{Transitions A} model and the $\chi_1$-$q$ \textsc{Transitions B} model. We find that the later is 3.4 times more favored by the data.

Based on the above results, we conclude that there are clues in the data that the $\chi_1$ distribution does not vary with the $q$ distribution consistently, which is not easy is understood with some simplest (e.g., the mixture of first and second generation mergers) hierarchical scenarios. This inconsistency disappears when an additional sub-population/component is introduced for the low-spin BBHs. However, There is no strong evidence that this sub-population/component should exist in current data.

\subsection{The Fast Spinning Secondary}
The (2+1)G scenario expect a slowly spinning secondary assuming an efficient angular momentum transportation in the progenitor star \citep{2018A&A...616A..28Q,2020A&A...635A..97B,2020A&A...636A.104B}. Though the spin magnitudes of secondary BH ($\chi_2$) are generally poorly constrained, some of the observed BBHs possibly contained fast spinning secondaries. 46 out of 259 events are more likely to have $\chi_2>0.5$ according to the posteriors inferred by \citet{2024PhRvD.109b2001A,2023PhRvX..13d1039A,2026ApJ..1004L..22A,2026arXiv260527225T}\footnote{We caution that this is just a demonstration of the original data, and they are affected by the astrophysical distributions, priors in the parameter estimation process, the detector noise and the selection effects.}. By comparing the Bayesian evidences, we find that the population models with spinning secondary are more supported: the $\chi_{12}$ \textsc{Transitions} A model is $\sim 7$ times more favored, and the $\chi_{12}$ \textsc{Transitions} B model is $\sim 16$ times more favored, than the $\chi_{1}$ \textsc{Transitions} model. Inferred from the $\chi_{12}$ \textsc{Transitions} B model, in the component mass range of $m_{\rm t1} \le m_i < m_{\rm t2}$, the fraction of systems with fast spinning primaries is $f_{1,1}^{\rm 2nd}=0.68 ^{+ 0.29 }_{- 0.41 }$, while the fractions of systems with fast spinning secondary is $f_{2,2}^{\rm 2nd}=0.31 ^{+ 0.50 }_{- 0.28 }$. Given the large uncertainties of $f_{2,2}^{\rm 2nd}$, we conclude that there could be at most $70\%$ BBHs with fast spinning secondary (at $90\%$ credibility) in the interval of $m_{\rm t1} \le m_2 < m_{\rm t2}$. In the $m_i > m_{\rm t3} $ mass range, both $f_{1,2}^{\rm 4th}$ and $f_{2,2}^{\rm 4th}$ have most of their posterior supports at $\sim 1$, and their $90\%$ lower limits are $0.53$ and $0.32$ respectively. The event with most prominent spinning secondary to date is GW231123\_135430, with its $\chi_2>0.7$ at $63\%$ probability \citep{2025ApJ...993L..25A}. We further investigate the impact of this single event on the population inference by excluding it in the analyses. We find that this event strongly affects the Bayes factors: both the $\chi_{12}$ \textsc{Transitions} A model and the $\chi_{12}$ \textsc{Transitions} B model have $\frac{1}{3}<\mathcal{B}<1$ against the baseline model. With the above results, we conclude that GW231123\_135430 is the main source for the evidence of spinning secondaries in population level. We can neither confirm nor rule out their existences for the rest events.

\subsection{The Maximum Mass Problem}
\begin{figure*}[ht!]
\centering 
\includegraphics[width=0.5\linewidth]{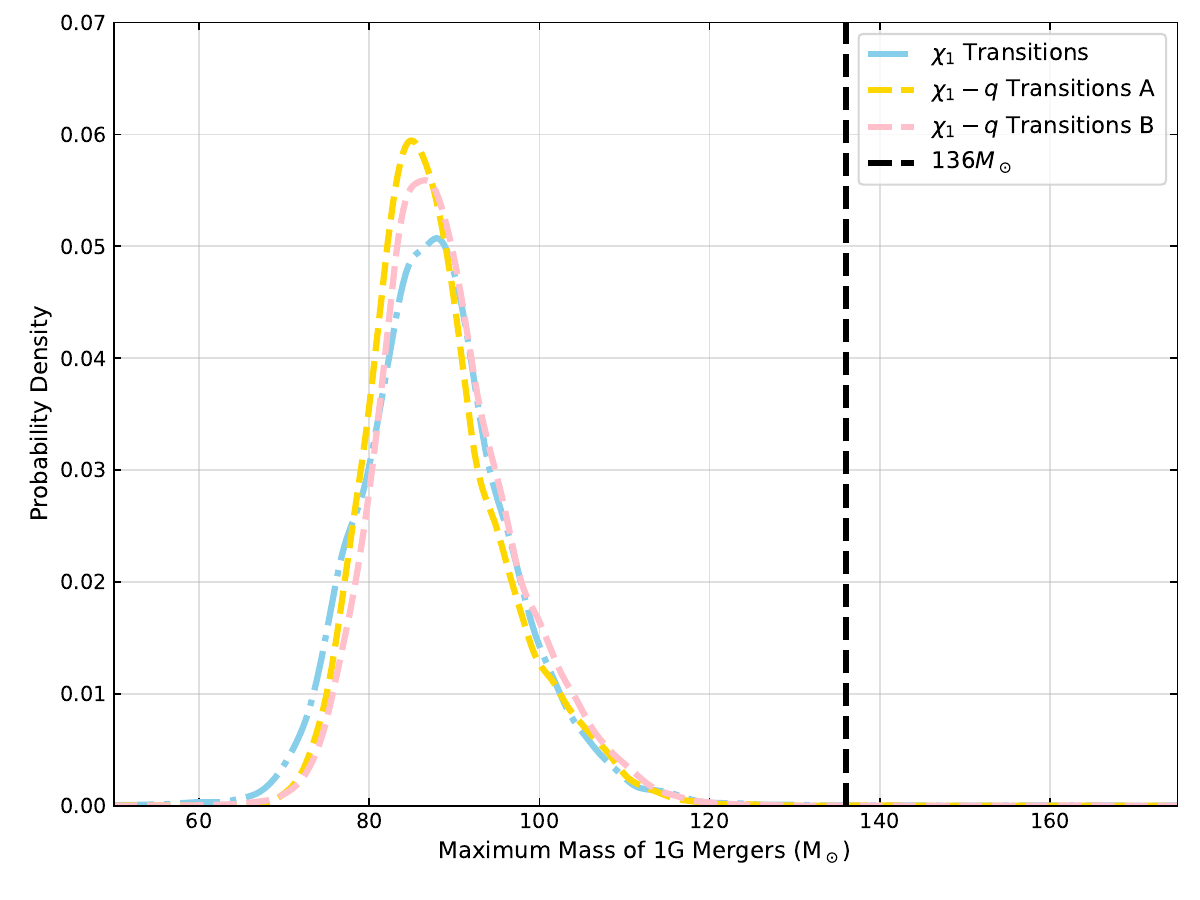}
\caption{Comparing the maximum mass of 2G black holes derived from the posteriors of the third transition mass ($m_{\rm t,3}$) with the maximum mass of the overall mass distribution. The vertical dashed line represent $m=136\mathrm{M_\odot}$, below which the posterior support for $m_{\rm max}$ drop dramatically. \label{fig:2G_masses}}
\end{figure*}

The third transition mass after which the high spin population become dominant is $m_{\rm t3} =  43.78 ^{+ 7.68 }_{- 6.26 }\ {\rm M_\odot}$ (inferred with the $\chi_{1}$ \textsc{Transitions} model). Previous studies also found similar masses where the properties of spin distributions change, and interpreted these masses as the lower edge of PISN gap \citep{2022ApJ...941L..39W,2026PhRvL.137b1403B,2025arXiv250909123A,2026NatAs.tmp..111A}. In our fiducial prior for the primary mass distribution, the maximum mass is fixed at $m_{\rm max}= 300\ \mathrm{M_\odot}$, identical to the treatment in \citet{2026arXiv260527226T}. However, if only 2G BHs are presented above $m_{\rm t,3}$, this constraint is incompatible with the prior choice since $300\ \mathrm{M_\odot} \gg 2\times m_{\rm t,3}$. To further investigate this problem, we let $m_{\rm max}$ to be a free parameter, redo the inference, and obtain posteriors for $m_{\rm max}$. The posterior support extend to the upper bound ($300\ \mathrm{M_\odot}$) of our prior. Below $\sim 136\ \mathrm{M_\odot}$, the posterior support drop dramatically. In figure \ref{fig:2G_masses}, we compare $136\ \mathrm{M_\odot}$ with twice the transition masses\footnote{In practice, there are a few percents of gravitational mass lost during merger, which is not accounted here.} inferred from different models. In all cases, the posterior supports of $2 \times m_{\rm t,3}$ fall to zero at $\sim 120 \mathrm{M_\odot}$, which bring challenges to the (2+1)G channel. The heaviest system observed is GW231123\_135430, with $m_1=134^{+23}_{-18}\mathrm{M_\odot}$ and $m_2=101^{+22}_{-50}\mathrm{M_\odot}$ \citep{2025ApJ...993L..25A}. After excluding this event, we find that the posterior of $m_{\rm max}$ peaks at $\sim 80\ {\rm M_\odot}$.

\subsection{The Width Issue}
\begin{figure*}[ht!]
\centering 
\includegraphics[width=0.45\linewidth]{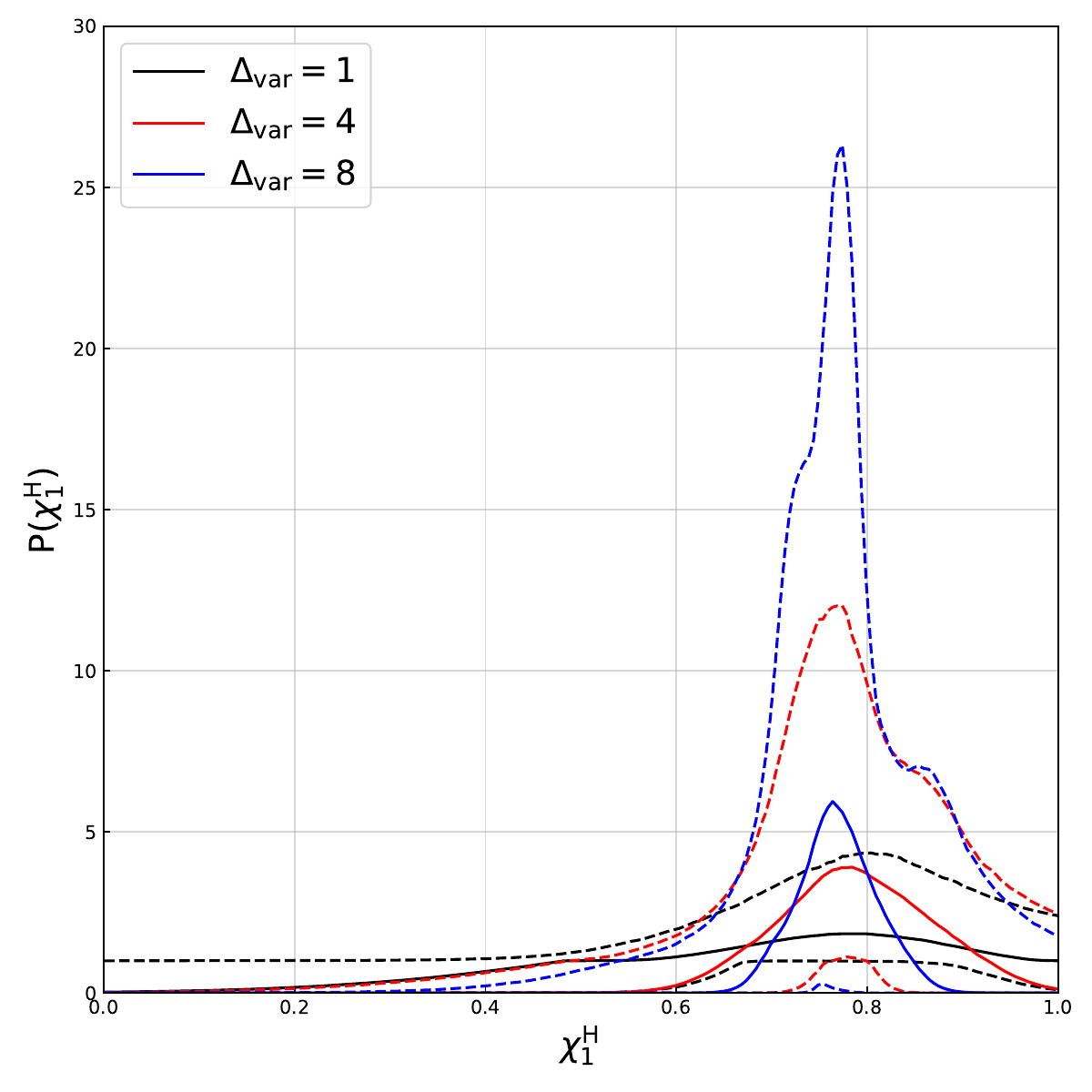}
\includegraphics[width=0.45\linewidth]{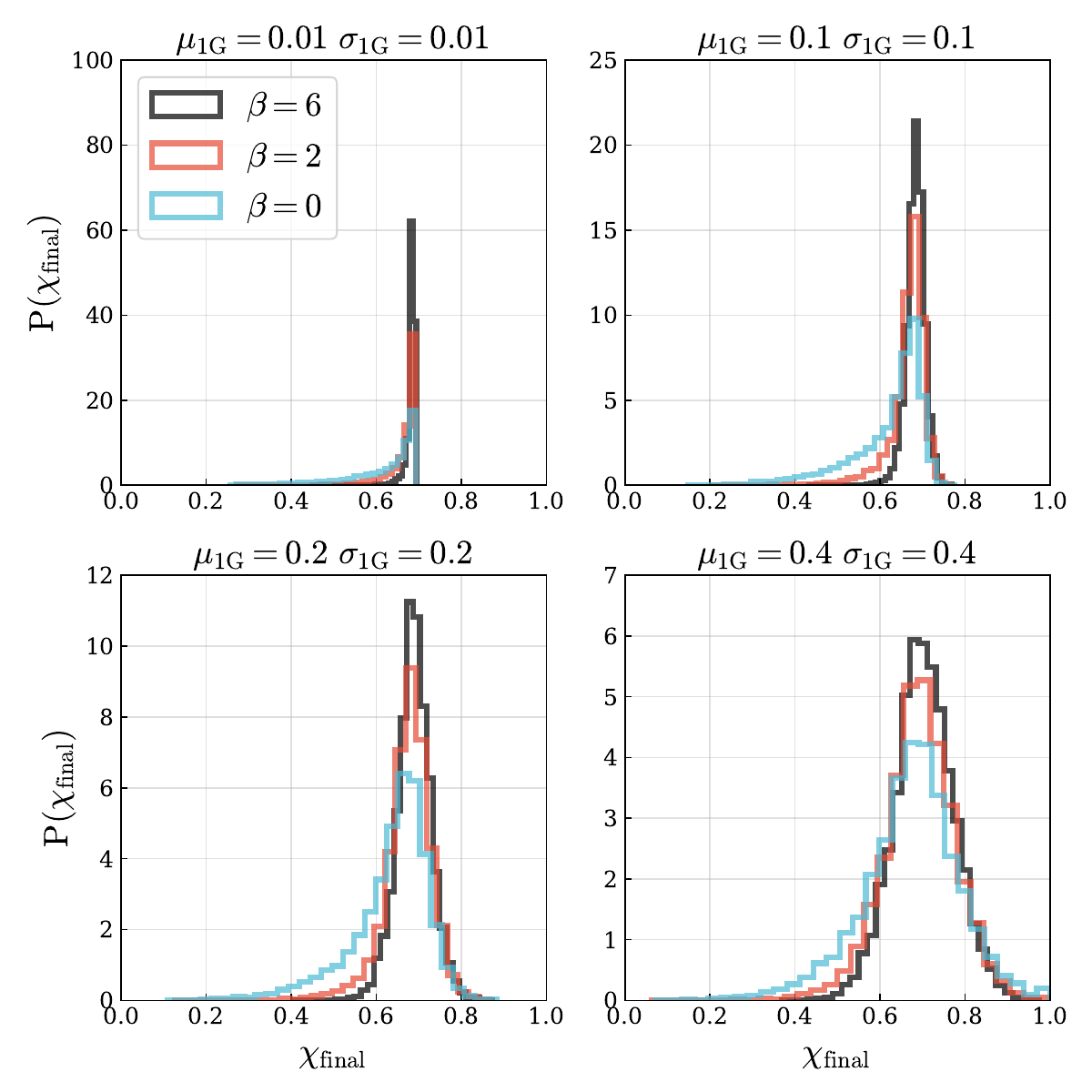}
\caption{Left: dimensionless spin magnitude distribution of primary BH inferred with the $\chi_1$ \textsc{Transitions} model, with different maximum variance limits. Right: spins of new born 2G BHs drawn from different populations. The natal spins are drawn from a Gaussian distribution with mean and variance of $\mu_{\rm 1G}$ and $\sigma_{\rm 1G}$ respectively, while the mass ratios are dran from a power-law distribution with index $\beta$. \label{fig:2G_spin}}
\end{figure*}

The constraints of spin magnitude distributions for the high spin population are shown in the left panel of Figure \ref{fig:2G_spin}. In the right panel of the Figure, we show final spins of the new born 2G BHs drawn from different populations with distinct natal spins and paring parameter $\beta$. The spins of both 1G component BHs are assumed to be iso-tropically distributed. As what is demonstrated, for populations with low/negligible natal spins ($\mu_{\rm 1G},\sigma_{\rm 1G} \leq 0.2$), the simulated 2G BHs can barely have dimensionless spin magnitudes above 0.8, whereas a significant fraction ($0.31^{+0.38}_{-0.16}$, using the $\chi_{1}$ \textsc{Transitions} model) of our inferred population lies above this value. In hierarchical Bayesian inference, a maximum variance is generally required on the population likelihood estimator to prevent numerical instabilities and biases arising from finite-sample Monte Carlo integration \citep{2022arXiv220400461E}. In our study, we set a maximum variance of 1 by default. To investigate whether the shape of the inferred spin magnitude  distributions are sensitive to this choice, we repeat the inference with variance thresholds of 4 and 8. As the threshold is relaxed, we find that the posterior distribution of $\sigma^{\rm II}_{a}$ shifts toward smaller values, while $\mu^{\rm II}_{a}$ remains consistent. Though in order to suppress numerical instabilities we do not test larger thresholds, there is no evidence for the high spin population ends at $a < 0.8$ with current data. Considering the above results, we conclude that with current inference framework and data, we the $\chi_1$ distribution is likely broader than what is expected in the (2+1)G channel for the high spin population.

\section{Summary and Discussion}\label{sec:summary}

In this study, we have constructed phenomenologically models to study the population properties of merging black holes, aiming at testing the the simplest (2+1)G channel. According to the population properties for the dimensionless spin parameters, the primary mass can be divided into four intervals, and the inferred transition masses are highly consistent with the ones obtained with $\chi_{\rm eff}$ \citep{2025arXiv251105316T,2026arXiv260527226T}. We point out four problems/issues that prevent interpreting the whole population as simply the combination of one (1+1)G subclass and one (2+1)G subclass. The event GW231123\_135430 has great impacts on the population properties, causing ``the existence of fast spinning secondary" and ``the maximum mass problem".

Several recent studies have suggested that the BBH population in GWTC-5.0 may comprise as many as four subpopulations \citep{2026arXiv260722011G,2026arXiv260728622R}. In our analysis, the trends in Fig.~\ref{fig:beta_r1_m1} and the constraints on the $\chi_1$-$q$ \textsc{Transitions B} model indicate the possible presence of an additional subpopulation with low $\chi_1$ and small $q$, which is consistent with the ``horizontal'' component reported by \citet{2026arXiv260722011G} to some extent. However, the Bayesian model comparison provides no strong evidence that this three-subpopulation model is preferred over the simpler two-subpopulation scenario (the $\chi_1$-$q$ \textsc{Transitions A} model). If this component is real, its low spins cannot be accounted for by the hierarchical merger scenario. Binary evolution simulations show that BBH systems with similarly low mass ratios can be produced either through the SMT channel without mass-ratio reversal (MRR) \citep{2026ApJ..1009..162C} or through MRR driven by the CE phase \citep{Hu2026}, although the latter would also generate relatively large aligned spins via tidal interactions. Future gravitational wave observations of BHs in the $\sim 10-40\,{\rm M}_\odot$ mass range are expected to provide stronger evidence for the existence of distinct binary evolution channels.

We find that the fraction of low-$\chi_1$ systems does not vary monotonically with mass, in contrast to the trend appeared GWTC-3.0. If the low-$\chi_1$ systems are interpreted as $(1{+}1)\mathrm{G}$ mergers, this behavior can be understood within the framework of stellar evolution theory.
The explodability of massive stars depends non-monotonically on their initial masses, primarily because of the behavior of shell carbon burning and the resulting presupernova core structure \citep{2014Sukhbold, 2020ApJ...890...43C, 2025arXiv250211012X}. In particular, a possible island of BH formation has been predicted at initial stellar masses of approximately $M_{\rm ZAMS}=18 - 25\, \mathrm{M_\odot}$, where higher core compactness favors BH formation over successful supernova explosions, although its precise location is sensitive to uncertainties in stellar evolution \citep{2023RAA....23a5014X}. This may imprint non-monotonic features on the mass distribution of 1G BHs, potentially influencing the relative contribution of low-spin BBH mergers, although a quantitative connection requires modeling the remnant masses and merger efficiencies of different formation channels, which can be further investigated in future works. Alternatively, under suitable stellar structure and physical processes, rapidly spinning BHs in the $m_{\rm t,1}$-$m_{\rm t,2}$ mass interval can also be produced by low-metallicity stars: at lower metallicities, stellar wind mass loss is reduced \citep{2022ARA&A..60..203V}, allowing stars to retain more angular momentum and potentially favouring chemically homogeneous evolution (e.g., \citet{2005A&A...443..643Y}). Wind mass loss during core helium burning is particularly relevant for the angular momentum retained at core collapse. An interesting recent development in stellar wind physics is the mass-dependent transition from optically thin to optically thick winds. Above a metallicity-dependent mass (or luminosity) threshold, multiple scattering becomes increasingly important, resulting in a dichotomy between the weaker winds of stripped He stars \citep{2017A&A...607L...8V} and the stronger winds of classical WR stars \citet{2020A&A...634A..79S,2020MNRAS.499..873S}. This could potentially be reflected in the mass dependence of natal BH spins.Tidal interactions in sufficiently tight binaries may spin up the progenitor of the second-born black hole \citep{2018A&A...616A..28Q}. If mass-ratio reversal occurs during binary evolution, the 
initially less massive secondary can become more massive \citep{Hu2026} and hence form rapidly rotating black hole through efficient tidal interactions \citep{2018A&A...616A..28Q}.

The maximum mass problem could be eased if the inferred $m_{\rm t,3}$ does not closely trace the onset of PISN gap. By using flexible models with mass cutoffs, \citet{2026SCPMA..6999562W,2026arXiv260701121L} inferred truncating mass for low-spin population at $\sim 68$ and $\sim 54$ with GWTC-4.0 and GWTC-5.0 data respectively. A higher value of the onset mass of mass gap in the secondary mass distribution was also suggested in \citet{2026ApJ...998L..20R}.

\begin{acknowledgments}
This work is supported by the National Natural Science Foundation of China (No. 12203101). This research has made use of data and software obtained from the Gravitational Wave Open Science Center (https://www.gw-openscience.org), a service of LIGO Laboratory, the LIGO Scientific Collaboration and the Virgo Collaboration. LIGO is funded by the U.S. National Science Foundation. Virgo is funded by the French Centre National de Recherche Scientifique (CNRS), the Italian Istituto Nazionale della Fisica Nucleare (INFN) and the Dutch Nikhef, with contributions by Polish and Hungarian institutes.
\end{acknowledgments}

\software{Bilby \citep[version 1.1.4, ascl:1901.011,  \url{https://git.ligo.org/lscsoft/bilby/}][]{2019ascl.soft01011A},
          PyMultiNest \citep[version 2.11, ascl:1606.005, \url{https://github.com/JohannesBuchner/PyMultiNest}][]{2016ascl.soft06005B},
          }
          
\appendix

\section{Statistical Framework and Data selections}\label{sec:APP_A}

The hierarchical likelihood including selection effects reads
\begin{equation}
\ln\mathcal{L}(\{d\}\,|\,\Lambda)=
\sum_{i=1}^{N_{\rm obs}}
\ln\!\left\langle
\frac{\mathcal{R}_0\,p_{\rm pop}(\theta\,|\,\Lambda)}
     {\pi_{\rm PE}(\theta)}\right\rangle_{\!i}
\;-\;R_0\,T_{\rm obs}\,\big\langle VT\big\rangle(\Lambda),
\end{equation}
where $\langle\cdot\rangle_i$ is a Monte-Carlo average over the posterior
samples of event $i$ and $\langle VT\rangle$ is estimated from the found
injections. Monte-Carlo convergence is enforced by rejecting (through a
steep penalty in $\ln\mathcal{L}$) any point in parameter space for which
the total effective variance of the two estimators exceeds unity. Posterior
samples are obtained with \textsc{MultiNest} via \textsc{Bilby} \citep{2019ascl.soft01011A,2016ascl.soft06005B}. We use selection criteria identical to that of \citet{2026arXiv260527226T}, resulting in 259 BBH samples with $FAR<1\,{\rm yr}^{-1}$.

\section{Priors and Additional Models}\label{sec:APP_B}

\subsection{Priors for the Parametric Models}
\label{sec:parametrics}

For the parametric models described in Sec.\ref{sec:models}, we adopt the same $\mathrm{P}(m_1)$ and $\mathrm{P}(z)$ as those in the \textsc{Default BBH} model of \citet{2026arXiv260527226T}. In the $\chi_1$ \textsc{Transitions} model, we also use $\mathrm{P}(q\mid m_1)$ identical to the \textsc{Default BBH} model. We keep the priors for the hyper-parameters in these functions consistent with the settings in \citet{2026arXiv260527226T}. The priors for the rest hyper-parameters are listed in Table \ref{tab:ana_priors}.

\begin{table}
\centering
\caption{Priors for the hyper-parameters in the parametric models described in Sec.\ref{sec:models}. $U(l,h)$ denotes a uniform distribution.}
\label{tab:ana_priors}
\begin{tabular}{llll}
\hline\hline
Parameter & Description & Prior & valid models \\
\hline
$m_{\rm t,1}$ & the first transition mass [$\mathrm{M_\odot}$] & $U(5,30)$ & all\\
$m_{\rm t,2}$ & the second transition mass [$\mathrm{M_\odot}$] & $U(m_{\rm t,1},m_{\rm t,1}+20)$ & all\\
$m_{\rm t,3}$ & the third transition mass [$\mathrm{M_\odot}$] & $U(m_{\rm t,2},m_{\rm t,2}+80)$ & all\\
$\mu_{\rm a}^{\rm L}$ & peak of $a$ distribution for 1G BHs & $U(0,1)$ & all\\
$\sigma_{\rm a}^{\rm L}$ & standard deviation of $a$ distribution for 1G BHs & $U(0.05,0.5)$ & all\\
$\mu_{\rm a}^{\rm H}$ & peak of $a$ distribution for 2G BHs & $U(0,1)$ & all\\
$\sigma_{\rm a}^{\rm H}$ & standard deviation of $a$ distribution for 2G BHs & $U(0.05,0.5)$ & all\\
$\mu_{\rm ct}^{\rm L}$ & peak of $\cos\theta$ distribution for 1G BHs & $U(-1,1)$ & all\\
$\sigma_{\rm ct}^{\rm L}$ & standard deviation of $\cos\theta$ distribution for 1G BHs & $U(0.1,4)$ & all\\
$\mu_{\rm ct}^{\rm H}$ & peak of $\cos\theta$ distribution for 2G BHs & $U(-1,1)$ & all\\
$\sigma_{\rm ct}^{\rm H}$ & standard deviation of $\cos\theta$ distribution for 2G BHs & $U(0.1,4)$ & all\\
$f_1^{\rm 2nd}$ & the fraction of systems with 2G primary BHs in the second $m_1$ interval & $U(0,1)$ & all\\
$f_1^{\rm 4th}$ & the fraction of systems with 2G primary BHs in the fourth $m_1$ interval & $U(0,1)$ & all\\

\hline
$\mu_{\rm q}^{\rm L}$ & peak of mass ratio distribution for 1G mergers & $U(0,1)$ & $\chi_1$-$q$A\\
$\sigma_{\rm q}^{\rm L}$ & standard deviation of mass ratio distribution for 1G mergers & $U(0.05,1)$ & $\chi_1$-$q$A\\
$\mu_{\rm q}^{\rm H}$ & peak of mass ratio distribution for 2G mergers & $U(0,1)$ & $\chi_1$-$q$A\\
$\sigma_{\rm q}^{\rm H}$ & standard deviation of mass ratio distribution for 2G mergers & $U(0.05,1)$ & $\chi_1$-$q$A\\

\hline
$\mu_{\rm q}^{\rm ex}$ & mean of the extra Gaussian component in $q$ distribution & $U(0,1)$ & $\chi_1$-$q$B\\
$\mu_{\rm q}^{\rm ex}$ & standard deviation of the extra Gaussian component in $q$ distribution & $U(0,1)$ & $\chi_1$-$q$B\\
$\eta_{\rm q}^{\rm ex}$ & branch ratio of the extra Gaussian component in $q$ distribution & $U(0,1)$ & $\chi_1$-$q$B\\
\hline
$f_{2,j}^{\rm 2nd}$ & the fraction of systems with 2G secondary BHs in the 2nd $m_j$ interval & $U(0,1)$ & $\chi_{12}$-$q$A/B\\
$f_{2,j}^{\rm 4th}$ & the fraction of systems with 2G secondary BHs in the 4th $m_j$ interval & $U(0,1)$ & $\chi_{12}$-$q$A/B\\

\hline\hline
\end{tabular}
\end{table}

\subsection{The \textsc{PS-Fraction} model}
\label{sec:ps_fraction}

Instead of prescribing a piecewise transition structure, we also construct a
maximally flexible, non-parametric counterpart in which every
mass-dependent quantity is described by a cubic spline in $\ln m_1$. Since
this model is applied to the two-dimensional effective-spin space
$(\chi_{\rm eff},\chi_p)$ rather than to the component spins, we write the
population as
\begin{equation}
\mathcal{PS}(m_1)\;
\mathcal{PL}_{\beta(m_1)}(m_2\,|\,m_1)\;
\Big[\,f_{\rm I}(m_1)\,\mathcal{G}(\chi_{\rm eff},\chi_p)
      +\big(1-f_{\rm I}(m_1)\big)\,\mathcal{R}(\chi_{\rm eff},\chi_p)\,\Big]\;
\mathrm{P}(z),
\label{eq:ps_fraction}
\end{equation}
where all four ingredients are specified below. Hereafter we refer to this
model as the \textsc{PS-Fraction} model.

\subsubsection{Primary mass}

The primary mass distribution is a truncated power law with a smooth
low-mass onset, modulated by the exponential of a cubic spline
(``power-law $\times$ spline'', hence \textsc{PS}):
\begin{equation}
\mathcal{PS}(m_1)\;\propto\;
m_1^{-\alpha}\,
S(m_1\,|\,m_{\min},\delta_m)\,
\exp\!\big[s_m(\ln m_1)\big]\,
\mathbb{1}\big[m_{\min}<m_1<m_{\max}\big],
\label{eq:pm1}
\end{equation}
with the standard window function
\begin{equation}
S(m\,|\,m_{\min},\delta_m)=
\begin{cases}
0, & m\le m_{\min},\\[0.3em]
\left\{\exp\!\left[\dfrac{\delta_m}{m-m_{\min}}
      -\dfrac{\delta_m}{m-m_{\min}-\delta_m}\right]+1\right\}^{-1},
  & m_{\min}<m<m_{\min}+\delta_m,\\[0.9em]
1, & m\ge m_{\min}+\delta_m .
\end{cases}
\end{equation}
Here $s_m$ is a natural cubic spline with $N_m=15$ knots placed
logarithmically between $6\,M_\odot$ and $100\,M_\odot$, with knot heights
$\{n^m_i\}$; the spline is held constant outside the knot range so that
$\mathcal{PS}(m_1)$ reduces to a pure power law in the poorly measured
wings. The first knot height is fixed to $n^m_1\equiv0$ to remove the
perfect degeneracy between an overall spline offset and the rate
normalisation. The normalisation of Eq.~(\ref{eq:pm1}) is evaluated
numerically on a uniform grid of $1500$ points over
$m_1\in[2,200]\,M_\odot$.

\subsubsection{Mass ratio}

The secondary mass follows a power law whose slope is itself a free
function of the primary mass,
\begin{equation}
\mathcal{PL}_{\beta(m_1)}(m_2\,|\,m_1)=
\frac{\big[\beta(m_1)+1\big]\,m_2^{\beta(m_1)}}
     {m_1^{\beta(m_1)+1}-m_{\min}^{\beta(m_1)+1}},
\qquad m_{\min}<m_2<m_1,
\label{eq:pm2}
\end{equation}
where $\beta(m_1)=s_\beta(\ln m_1)$ is a natural cubic spline with
$N_\beta=6$ knots logarithmically spaced over $[4,150]\,M_\odot$ and knot
heights $\{n^\beta_i\}$. Equation~(\ref{eq:pm2}) is the non-parametric
generalisation of $\mathcal{T}_3'(q|m_1)$: any transition of the pairing
function is allowed to occur at any mass scale, and its sharpness is limited
only by the knot spacing. As a robustness test we also consider a
``softer'' variant with $N_\beta=10$ knots over $[6,120]\,M_\odot$, which
suppresses spurious high-curvature solutions at the boundaries.

\subsubsection{Spin}

The conditional spin distribution is a two-component mixture whose
branching ratio varies smoothly with $m_1$,
\begin{equation}
f_{\rm I}(m_1)=\Big[\,1+10^{-s_r(\ln m_1)}\Big]^{-1},
\label{eq:fraction}
\end{equation}
with $s_r$ a natural cubic spline with $N_r=8$ knots logarithmically spaced
over $[5,200]\,M_\odot$ and heights $\{n^r_i\}$. The logistic mapping
guarantees $f_{\rm I}\in(0,1)$ while allowing the mixture to be completely
dominated by either component at any mass.

Sub-population I describes slowly spinning, preferentially aligned binaries
and is modelled as a (correlated) bivariate truncated Gaussian,
\begin{equation}
\mathcal{G}(\chi_{\rm eff},\chi_p)=
\mathcal{N}_{[-1,1]}\big(\chi_{\rm eff}\,|\,\mu_\chi,\sigma_\chi\big)\;
\mathcal{N}_{[0,1]}\big(\chi_p\,|\,\mu_p+\rho\,\chi_{\rm eff},\sigma_p\big),
\label{eq:subpopI}
\end{equation}
where $\mathcal{N}_{[l,h]}$ denotes a normal distribution truncated to
$[l,h]$ and $\rho$ is fixed to zero in our baseline runs.

Sub-population II is designed to capture the locus occupied by binaries
containing a rapidly spinning black hole with an (almost) isotropically
oriented spin, as expected for hierarchical mergers. For a binary whose
spin budget is dominated by the primary with dimensionless spin $\chi_1$ and
tilt $\theta_1$ one has approximately
$\chi_{\rm eff}\propto \chi_1\cos\theta_1$ and $\chi_p\propto \chi_1\sin\theta_1$,
so that the population traces an elliptical ring in the
$(\chi_{\rm eff},\chi_p)$ plane \citep{2026arXiv260701121L,2019PhRvD.100d3027R,2021PhRvD.104h4002B, 2024ApJ...966L..16P}. We therefore adopt
\begin{equation}
\mathcal{R}(\chi_{\rm eff},\chi_p)=\frac{1}{\mathcal{Z}}
\exp\!\left[-\left(\frac{r-1}{\sigma_r}\right)^{2}\right] p_t(t),
\qquad
r=\sqrt{\left(\frac{\chi_{\rm eff}}{a}\right)^{2}
        +\left(\frac{\chi_p}{b}\right)^{2}},
\qquad
t=\arctan\!\frac{\chi_{\rm eff}/a}{\chi_p/b},
\label{eq:subpopII}
\end{equation}
where $a$ and $b$ are the semi-axes of the ring in the $\chi_{\rm eff}$ and
$\chi_p$ directions, $\sigma_r$ is its fractional radial width, and
\begin{equation}
p_t(t)\;\propto\;
\exp\!\big[s_t(t)\big]\,\cos t\,
\mathcal{N}_{[-1,1]}\big(\sin t\,|\,1,\sigma_t\big)\,
\mathbb{1}\big[t_{\min}<t<t_{\max}\big]
\label{eq:pt}
\end{equation}
controls how the probability is distributed along the ring. The factor
$\cos t$ makes $p_t$ uniform in $\sin t\,(\propto\cos\theta_1$ on the ring$)$,
i.e.\ it corresponds to an \emph{isotropic} tilt distribution; the residual
truncated Gaussian with $\sigma_t=100$ is essentially flat and only serves to
regularise the edges. The spline $s_t$ (six knots uniformly spaced over
$[-\pi/2,\pi/2]$) and the angular support $[t_{\min},t_{\max}]$ allow
controlled departures from isotropy, e.g.\ a preference for aligned
($t\to0^{+}$ side) configurations; in the runs reported here they are fixed
to the isotropic, full-support case ($n^t_i\equiv0$,
$t_{\min}=-\pi/2$, $t_{\max}=\pi/2$). 

\subsubsection{Redshift and likelihood}

As in the other models, the merger rate density evolves as
$\mathcal{R}(z)=R_0(1+z)^{\gamma}$, and
$\mathrm{P}(z)\propto (1+z)^{\gamma-1}\,\mathrm{d}V_c/\mathrm{d}z$. 

\begin{table}
\centering
\caption{Priors of the \textsc{PS-Fraction} model, Eq.~(\ref{eq:ps_fraction}).
$U(l,h)$ denotes a uniform distribution, $\mathcal{N}_{[l,h]}(\mu,\sigma)$ a
normal distribution truncated to $[l,h]$, and ``--'' a parameter held fixed.
Spline knots are logarithmically spaced in mass (uniformly in $t$ for
$s_t$).}
\label{tab:priors}
\begin{tabular}{llll}
\hline\hline
Parameter & Description & Prior & Knot locations \\
\hline
\multicolumn{4}{l}{\textit{Rate and redshift evolution}}\\
$R_0$ & local merger rate density [$\mathrm{Gpc^{-3}\,yr^{-1}}$] & $U(1,100)$ & \\
$\gamma$ & power-law index of $\mathcal{R}(z)\propto(1+z)^{\gamma}$ & $U(0,5)$ & \\
\hline
\multicolumn{4}{l}{\textit{Primary mass, Eq.~(\ref{eq:pm1})}}\\
$\alpha$ & power-law slope of the base function & $U(0,8)$ & \\
$m_{\min}$ & minimum black hole mass [$M_\odot$] & $U(2,10)$ & \\
$m_{\max}$ & maximum black hole mass [$M_\odot$] & $U(80,200)$ & \\
$\delta_m$ & width of the low-mass smoothing window [$M_\odot$] & $5$ & \\
$n^m_1$ & first spline height (fixed for normalisation) & $0$ & $6\,M_\odot$ \\
$n^m_{2\text{--}15}$ & spline heights of $s_m$ & $\mathcal{N}_{[-20,20]}(0,2)$ & $15$ knots, $[6,100]\,M_\odot$ \\
\hline
\multicolumn{4}{l}{\textit{Mass ratio, Eq.~(\ref{eq:pm2})}}\\
$n^\beta_{1\text{--}6}$ & spline heights of $\beta(m_1)$ & $U(0,8)$ & $6$ knots, $[4,150]\,M_\odot$ \\
$n^\beta_{1\text{--}10}$ & (``softer $\beta$'' variant) & $U(0,8)$ & $10$ knots, $[6,120]\,M_\odot$ \\
\hline
\multicolumn{4}{l}{\textit{Mixing fraction, Eq.~(\ref{eq:fraction})}}\\
$n^r_{1\text{--}8}$ & spline heights of $s_r$ & $U(-2,2)$ & $8$ knots, $[5,200]\,M_\odot$ \\
$n^r_{1\text{--}8}$ & (wide-prior variant) & $U(-4,4)$ & \\
\hline
\multicolumn{4}{l}{\textit{Sub-population I, Eq.~(\ref{eq:subpopI})}}\\
$\mu_\chi$ & mean of $\chi_{\rm eff}$ & $U(-0.2,0.2)$ & \\
$\log_{10}\sigma_\chi$ & log width of $\chi_{\rm eff}$ & $U(-1.5,0.5)$ & \\
$\mu_p$ & mean of $\chi_p$ & $U(0,0.3)$ & \\
$\log_{10}\sigma_p$ & log width of $\chi_p$ & $U(-1.5,0.5)$ & \\
$\rho$ & $\chi_{\rm eff}$--$\chi_p$ correlation coefficient & $0$ & \\
\hline
\multicolumn{4}{l}{\textit{Sub-population II, Eqs.~(\ref{eq:subpopII})--(\ref{eq:pt})}}\\
$a$ & semi-axis of the ring along $\chi_{\rm eff}$ & $U(0.3,1)$ & \\
$b$ & semi-axis of the ring along $\chi_p$ & $U(0.3,1)$ & \\
$\log_{10}\sigma_r$ & fractional radial width of the ring & $U(-1.5,0.5)$ & \\
$n^t_{1\text{--}6}$ & spline heights of $s_t$ (isotropy by default) & $0$ & $6$ knots, $[-\pi/2,\pi/2]$ \\
$t_{\min},t_{\max}$ & angular support along the ring & $-\pi/2,\ \pi/2$ & \\
$\sigma_t$ & regularising width in $\sin t$ & $100$ & \\
\hline\hline
\end{tabular}
\end{table}

\section{Corner Plots of Key parameters}\label{sec:APP_C}

\begin{figure*}[ht!]
\centering 
\includegraphics[width=1\linewidth]{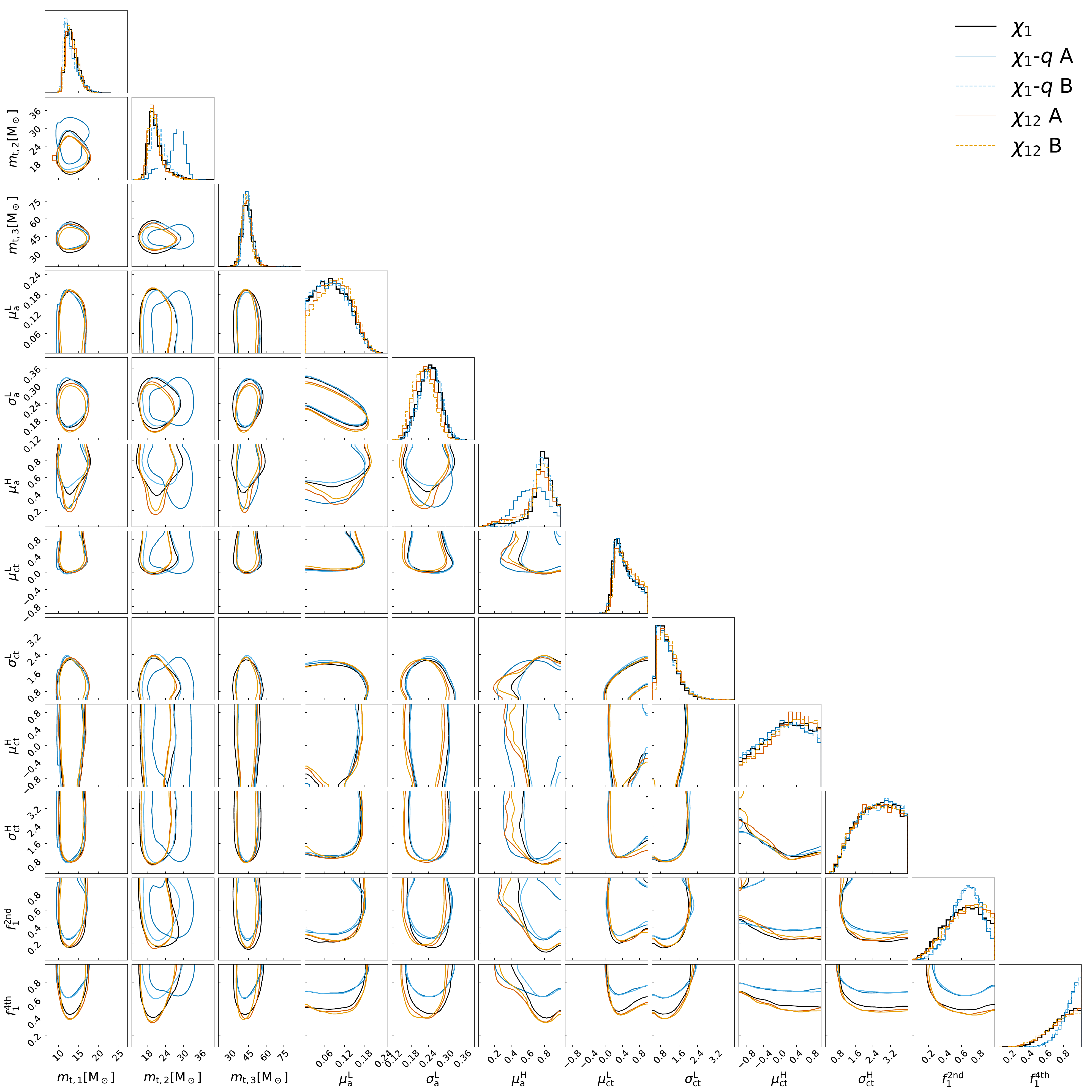}
\caption{Corner plots for the shared parameters in the analytical models as listed in Table \ref{tab:ana_priors}. The colored circles are the $90\%$ credible regions of posterior distributions. \label{fig:share}}
\end{figure*}

\begin{figure*}[ht!]
\centering 
\includegraphics[width=0.45\linewidth]{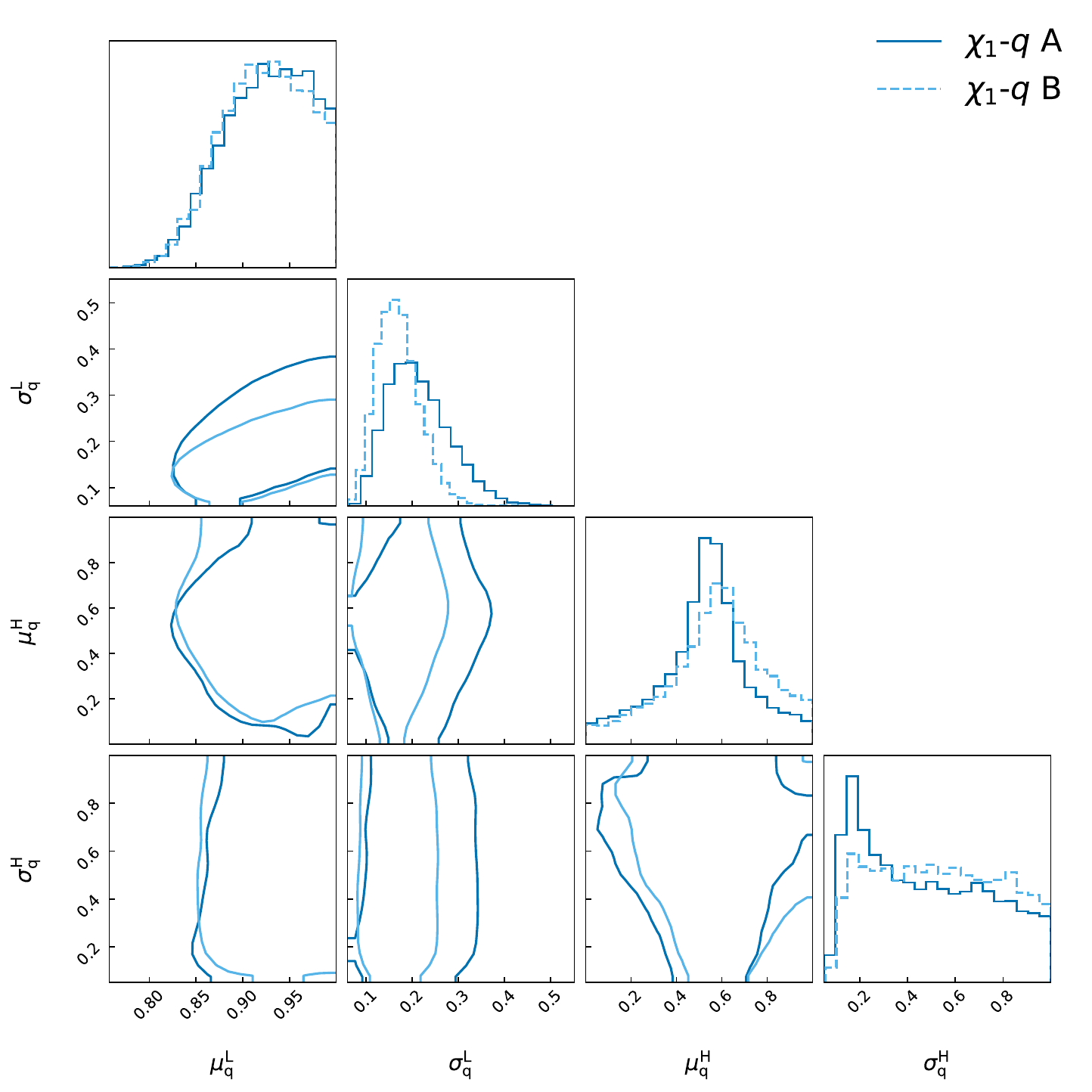}
\includegraphics[width=0.45\linewidth]{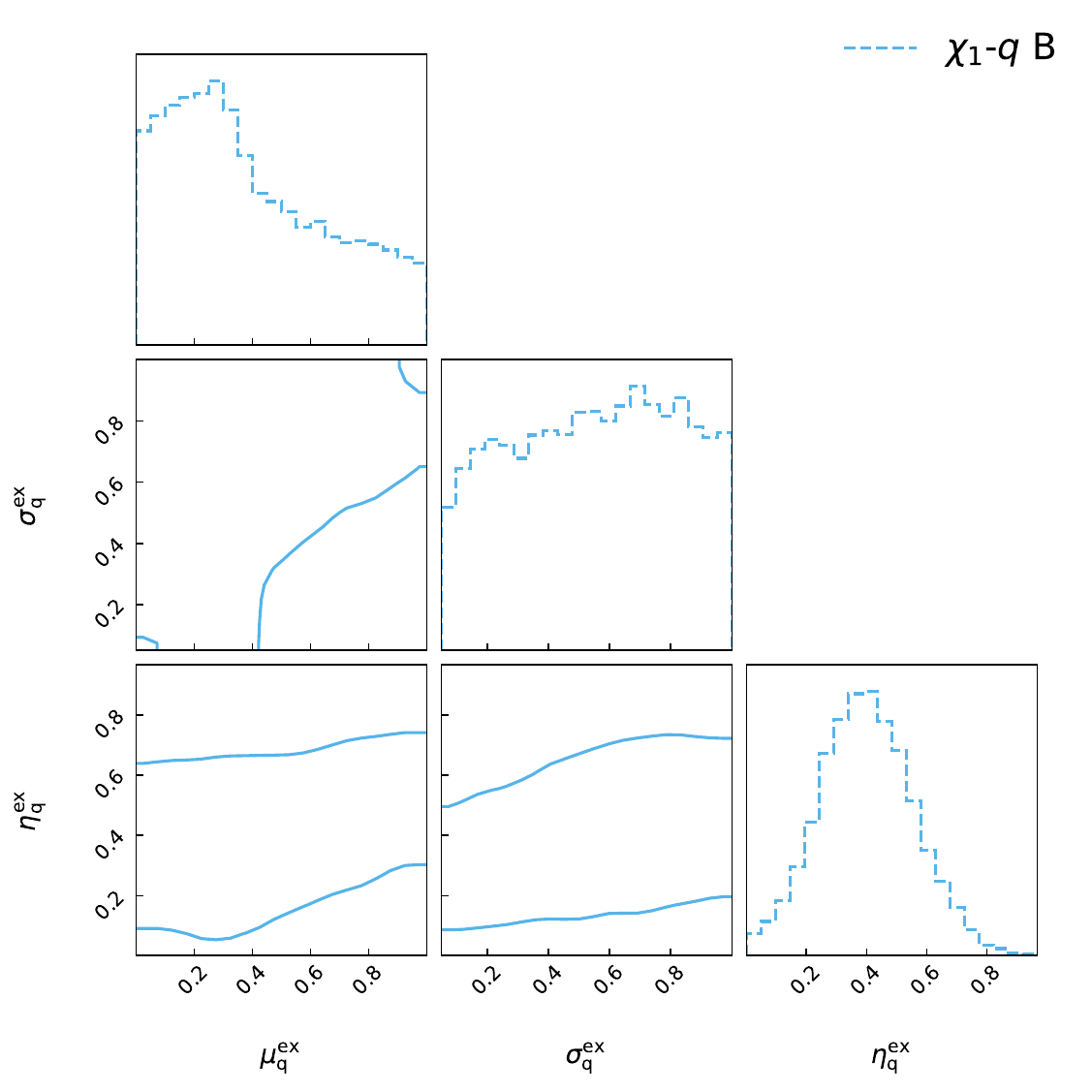}
\caption{Left: Corner plots for the shared parameters in the $\chi_1$-$q$ \textsc{Transitions} A/B model, describing the mass ratio distributions for sub-populations containing low-spin and high-spin primary BHs respectively. Right: Corner plots for the parameters describing the extra Gaussian component for the mass ratio distribution in the $\chi_1$-$q$ \textsc{Transitions} A/B model \label{fig:ch1q}} model.
\end{figure*}

\begin{figure*}[ht!]
\centering 
\includegraphics[width=0.5\linewidth]{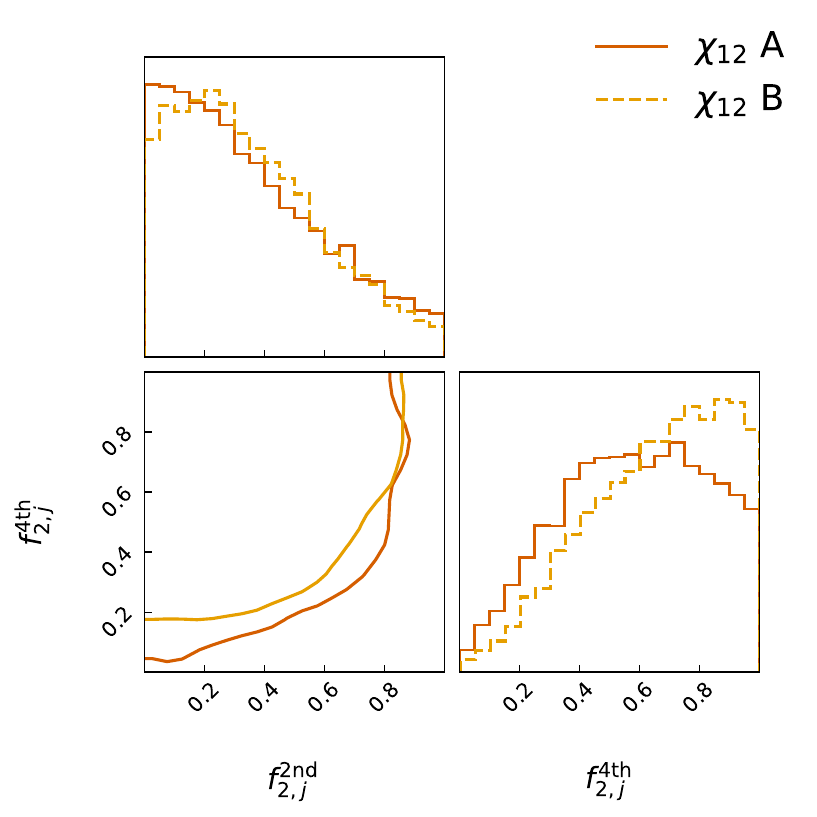}
\caption{Constraints on the parameters describing the fractions of systems with fast spinning secondary in the $\chi_{12}$ \textsc{Transitions} A model ($j=1$) and the $\chi_{12}$ \textsc{Transitions} B model ($j=2$). \label{fig:chi12}}
\end{figure*}

In this section, we provide the posterior distributions for the hyper-parameters to show how they are constrained in Figure \ref{fig:share}, Figure \ref{fig:ch1q}, and Figure \ref{fig:chi12}. Note that the constraints on the parameters for the primary mass function ($\mathrm{P}(m_1)$) as well as the redshift evolution ($\mathrm{P(z)}$) are not shown since they are very similar to that of \citet{2026arXiv260527226T}.

\clearpage

\bibliography{ref}{}

@ARTICLE{2019PhRvD.100d3027R,
       author = {{Rodriguez}, Carl L. and {Zevin}, Michael and {Amaro-Seoane}, Pau and {Chatterjee}, Sourav and {Kremer}, Kyle and {Rasio}, Frederic A. and {Ye}, Claire S.},
        title = "{Black holes: The next generation{\textemdash}repeated mergers in dense star clusters and their gravitational-wave properties}",
      journal = {\prd},
         year = 2019,
        month = aug,
       volume = {100},
       number = {4},
          eid = {043027},
        pages = {043027},
          doi = {10.1103/PhysRevD.100.043027},
archivePrefix = {arXiv},
       eprint = {1906.10260},
 primaryClass = {astro-ph.HE},
       adsurl = {https://scixplorer.org/abs/2019PhRvD.100d3027R}
}

@ARTICLE{2020MNRAS.499..873S,
       author = {{Sander}, Andreas A.~C. and {Vink}, Jorick S.},
        title = "{On the nature of massive helium star winds and Wolf-Rayet-type mass-loss}",
      journal = {\mnras},
         year = 2020,
        month = nov,
       volume = {499},
       number = {1},
        pages = {873-892},
          doi = {10.1093/mnras/staa2712},
archivePrefix = {arXiv},
       eprint = {2009.01849},
 primaryClass = {astro-ph.SR},
       adsurl = {https://scixplorer.org/abs/2020MNRAS.499..873S}
}

@ARTICLE{2020A&A...634A..79S,
       author = {{Shenar}, T. and {Gilkis}, A. and {Vink}, J.~S. and {Sana}, H. and {Sander}, A.~A.~C.},
        title = "{Why binary interaction does not necessarily dominate the formation of Wolf-Rayet stars at low metallicity}",
      journal = {\aap},
         year = 2020,
        month = feb,
       volume = {634},
          eid = {A79},
        pages = {A79},
          doi = {10.1051/0004-6361/201936948},
archivePrefix = {arXiv},
       eprint = {2001.04476},
 primaryClass = {astro-ph.SR},
       adsurl = {https://scixplorer.org/abs/2020A&A...634A..79S}
}

@ARTICLE{2017A&A...607L...8V,
       author = {{Vink}, Jorick S.},
        title = "{Winds from stripped low-mass helium stars and Wolf-Rayet stars}",
      journal = {\aap},
         year = 2017,
        month = nov,
       volume = {607},
          eid = {L8},
        pages = {L8},
          doi = {10.1051/0004-6361/201731902},
archivePrefix = {arXiv},
       eprint = {1710.02010},
 primaryClass = {astro-ph.SR},
       adsurl = {https://scixplorer.org/abs/2017A&A...607L...8V}
}

@ARTICLE{2005A&A...443..643Y,
       author = {{Yoon}, S.-C. and {Langer}, N.},
        title = "{Evolution of rapidly rotating metal-poor massive stars towards gamma-ray bursts}",
      journal = {\aap},
         year = 2005,
        month = nov,
       volume = {443},
       number = {2},
        pages = {643-648},
          doi = {10.1051/0004-6361:20054030},
archivePrefix = {arXiv},
       eprint = {astro-ph/0508242},
 primaryClass = {astro-ph},
       adsurl = {https://scixplorer.org/abs/2005A&A...443..643Y}
}

@ARTICLE{2022ARA&A..60..203V,
       author = {{Vink}, Jorick S.},
        title = "{Theory and Diagnostics of Hot Star Mass Loss}",
      journal = {\araa},
         year = 2022,
        month = aug,
       volume = {60},
        pages = {203-246},
          doi = {10.1146/annurev-astro-052920-094949},
archivePrefix = {arXiv},
       eprint = {2109.08164},
 primaryClass = {astro-ph.SR},
       adsurl = {https://scixplorer.org/abs/2022ARA&A..60..203V}
}

@ARTICLE{2026PhRvL.137b1404P,
       author = {{Plunkett}, Cailin and {Vitale}, Salvatore and {Callister}, Thomas and {Zevin}, Michael and {(Society Of Physicists Interested in Non-Aligned Spins (Spins))}},
        title = "{Signatures of a Subpopulation of Hierarchical Mergers in the GWTC-4 Gravitational-Wave Dataset}",
      journal = {\prl},
         year = 2026,
        month = jul,
       volume = {137},
       number = {2},
          eid = {021404},
        pages = {021404},
          doi = {10.1103/n6p4-ftgq},
archivePrefix = {arXiv},
       eprint = {2601.07908},
 primaryClass = {gr-qc},
       adsurl = {https://scixplorer.org/abs/2026PhRvL.137b1404P}
}

@ARTICLE{2026ApJ...999L..30V,
       author = {{Vijaykumar}, Aditya and {Farah}, Amanda M. and {Fishbach}, Maya},
        title = "{The Maximum Mass Ratio of Hierarchical Binary Black Hole Mergers May Cause the q─{\ensuremath{\chi}}$_{eff}$ Correlation}",
      journal = {\apjl},
         year = 2026,
        month = mar,
       volume = {999},
       number = {2},
          eid = {L30},
        pages = {L30},
          doi = {10.3847/2041-8213/ae4878},
archivePrefix = {arXiv},
       eprint = {2601.03457},
 primaryClass = {astro-ph.HE},
       adsurl = {https://scixplorer.org/abs/2026ApJ...999L..30V}
}

@ARTICLE{2026SCPMA..6999562W,
       author = {{Wang}, Yuan-Zhu and {Li}, Yin-Jie and {Gao}, Shi-Jie and {Tang}, Shao-Peng and {Fan}, Yi-Zhong},
        title = "{A new group of low-spin 50M$_{{\ensuremath{\odot}}}$-70M$_{{\ensuremath{\odot}}}$ black holes and the high pair-instability mass cutoff}",
      journal = {Science China Physics, Mechanics, and Astronomy},
         year = 2026,
        month = may,
       volume = {69},
       number = {9},
          eid = {299562},
        pages = {299562},
          doi = {10.1007/s11433-026-3004-6},
archivePrefix = {arXiv},
       eprint = {2510.22698},
 primaryClass = {astro-ph.HE},
       adsurl = {https://scixplorer.org/abs/2026SCPMA..6999562W}
}

@ARTICLE{Hu2026,
       author = {{Hu}, Rui-Chong and {Qin}, Ying and {Zhang}, Bing},
        title = "{Mass-ratio Reversal as an Alternative to Hierarchical Mergers for GW241011}",
      journal = {\apjl},
         year = 2026,
        month = sep,
       volume = {1009},
       number = {1},
          eid = {L5},
        pages = {L5},
          doi = {10.3847/2041-8213/aea21b},
       adsurl = {https://ui.adsabs.harvard.edu/abs/2026ApJ..1009L...5H}
}

@ARTICLE{2026ApJ..1009..162C,
       author = {{Chen}, Gina and {Breivik}, Katelyn and {van Son}, Lieke A.~C.},
        title = "{A Stellar Role Reversal: Multiple Features in the Mass and Mass Ratio Distributions of Merging Binary Black Holes from Stable Mass Transfer}",
      journal = {\apj},
         year = 2026,
        month = oct,
       volume = {1009},
       number = {2},
          eid = {162},
        pages = {162},
          doi = {10.3847/1538-4357/aea13f},
archivePrefix = {arXiv},
       eprint = {2606.26262},
 primaryClass = {astro-ph.SR},
       adsurl = {https://scixplorer.org/abs/2026ApJ..1009..162C}
}

@ARTICLE{2026arXiv260728622R,
       author = {{Ray}, Anarya and {Kalogera}, Vicky},
        title = "{A Four-dimensional Model-agnostic Probe into the Astrophysical Origins of Binary Black Hole Subpopulations}",
      journal = {arXiv e-prints},
         year = 2026,
        month = jul,
          eid = {arXiv:2607.28622},
        pages = {arXiv:2607.28622},
          doi = {10.48550/arXiv.2607.28622},
archivePrefix = {arXiv},
       eprint = {2607.28622},
 primaryClass = {astro-ph.HE},
       adsurl = {https://scixplorer.org/abs/2026arXiv260728622R}
}

@ARTICLE{2026arXiv260722011G,
       author = {{Guttman}, Nir and {Lasky}, Paul D. and {Thrane}, Eric},
        title = "{Revealing Four Subpopulations of Binary Black-Hole Mergers with the Fifth Gravitational-Wave Transient Catalog}",
      journal = {arXiv e-prints},
         year = 2026,
        month = jul,
          eid = {arXiv:2607.22011},
        pages = {arXiv:2607.22011},
          doi = {10.48550/arXiv.2607.22011},
archivePrefix = {arXiv},
       eprint = {2607.22011},
 primaryClass = {astro-ph.HE},
       adsurl = {https://scixplorer.org/abs/2026arXiv260722011G}
}

@ARTICLE{2026arXiv260701121L,
       author = {{Li}, Yin-Jie and {Wang}, Yuan-Zhu and {Tang}, Shao-Peng and {Fan}, Yi-Zhong},
        title = "{Smoking-gun evidence for hierarchical black-hole mergers}",
      journal = {arXiv e-prints},
         year = 2026,
        month = jul,
          eid = {arXiv:2607.01121},
        pages = {arXiv:2607.01121},
          doi = {10.48550/arXiv.2607.01121},
archivePrefix = {arXiv},
       eprint = {2607.01121},
 primaryClass = {astro-ph.HE},
       adsurl = {https://ui.adsabs.harvard.edu/abs/2026arXiv260701121L}
}

@ARTICLE{2021PhRvD.104h4002B,
       author = {{Baibhav}, Vishal and {Berti}, Emanuele and {Gerosa}, Davide and {Mould}, Matthew and {Wong}, Kaze W.~K.},
        title = "{Looking for the parents of LIGO's black holes}",
      journal = {\prd},
         year = 2021,
        month = oct,
       volume = {104},
       number = {8},
          eid = {084002},
        pages = {084002},
          doi = {10.1103/PhysRevD.104.084002},
archivePrefix = {arXiv},
       eprint = {2105.12140},
 primaryClass = {gr-qc},
       adsurl = {https://ui.adsabs.harvard.edu/abs/2021PhRvD.104h4002B}
}

@software{2016ascl.soft06005B,
       author = {{Buchner}, Johannes},
        title = "{PyMultiNest: Python interface for MultiNest}",
 howpublished = {Astrophysics Source Code Library, record ascl:1606.005},
         year = 2016,
        month = jun,
          eid = {ascl:1606.005},
archivePrefix = {ascl},
       eprint = {1606.005},
       adsurl = {https://ui.adsabs.harvard.edu/abs/2016ascl.soft06005B}
}

@software{2019ascl.soft01011A,
       author = {{Ashton}, Gregory and {H{\"u}bner}, Moritz and {Lasky}, Paul D. and {Talbot}, Colm and {Ackley}, Kendall and {Biscoveanu}, Sylvia and {Chu}, Qi and {Divarkala}, Atul and {Easter}, Paul J. and {Goncharov}, Boris and {Hernandez Vivanco}, Francisco and {Harms}, Jan and {Lower}, Marcus E. and {Meadors}, Grant D. and {Melchor}, Denyz and {Payne}, Ethan and {Pitkin}, Matthew D. and {Powell},, Jade and {Sarin}, Nikhil and {Smith}, Rory J.~E. and {Thrane}, Eric},
        title = "{Bilby: Bayesian inference library}",
 howpublished = {Astrophysics Source Code Library, record ascl:1901.011},
         year = 2019,
        month = jan,
          eid = {ascl:1901.011},
archivePrefix = {ascl},
       eprint = {1901.011},
       adsurl = {https://ui.adsabs.harvard.edu/abs/2019ascl.soft01011A}
}

@ARTICLE{2024ApJ...966L..16P,
       author = {{Payne}, Ethan and {Kremer}, Kyle and {Zevin}, Michael},
        title = "{Spin Doctors: How to Diagnose a Hierarchical Merger Origin}",
      journal = {\apjl},
         year = 2024,
        month = may,
       volume = {966},
       number = {1},
          eid = {L16},
        pages = {L16},
          doi = {10.3847/2041-8213/ad3e82},
archivePrefix = {arXiv},
       eprint = {2402.15066},
 primaryClass = {gr-qc},
       adsurl = {https://ui.adsabs.harvard.edu/abs/2024ApJ...966L..16P}
}

@ARTICLE{2018A&A...616A..28Q,
       author = {{Qin}, Y. and {Fragos}, T. and {Meynet}, G. and {Andrews}, J. and {S{\o}rensen}, M. and {Song}, H.~F.},
        title = "{The spin of the second-born black hole in coalescing binary black holes}",
      journal = {\aap},
         year = 2018,
        month = aug,
       volume = {616},
          eid = {A28},
        pages = {A28},
          doi = {10.1051/0004-6361/201832839},
archivePrefix = {arXiv},
       eprint = {1802.05738},
 primaryClass = {astro-ph.SR},
       adsurl = {https://ui.adsabs.harvard.edu/abs/2018A&A...616A..28Q}
}

@ARTICLE{2020A&A...635A..97B,
       author = {{Bavera}, Simone S. and {Fragos}, Tassos and {Qin}, Ying and {Zapartas}, Emmanouil and {Neijssel}, Coenraad J. and {Mandel}, Ilya and {Batta}, Aldo and {Gaebel}, Sebastian M. and {Kimball}, Chase and {Stevenson}, Simon},
        title = "{The origin of spin in binary black holes. Predicting the distributions of the main observables of Advanced LIGO}",
      journal = {\aap},
         year = 2020,
        month = mar,
       volume = {635},
          eid = {A97},
        pages = {A97},
          doi = {10.1051/0004-6361/201936204},
archivePrefix = {arXiv},
       eprint = {1906.12257},
 primaryClass = {astro-ph.HE},
       adsurl = {https://ui.adsabs.harvard.edu/abs/2020A&A...635A..97B}
}

@ARTICLE{2020A&A...636A.104B,
       author = {{Belczynski}, K. and {Klencki}, J. and {Fields}, C.~E. and {Olejak}, A. and {Berti}, E. and {Meynet}, G. and {Fryer}, C.~L. and {Holz}, D.~E. and {O'Shaughnessy}, R. and {Brown}, D.~A. and et al.},
        title = "{Evolutionary roads leading to low effective spins, high black hole masses, and O1/O2 rates for LIGO/Virgo binary black holes}",
      journal = {\aap},
         year = 2020,
        month = apr,
       volume = {636},
          eid = {A104},
        pages = {A104},
          doi = {10.1051/0004-6361/201936528},
archivePrefix = {arXiv},
       eprint = {1706.07053},
 primaryClass = {astro-ph.HE},
       adsurl = {https://ui.adsabs.harvard.edu/abs/2020A&A...636A.104B}
}

@ARTICLE{2026arXiv260527225T,
       author = {{The LIGO Scientific Collaboration} and {the Virgo Collaboration} and {the KAGRA Collaboration} and {Abac}, A.~G. and {Abe}, A. and {Abouelfettouh}, I. and {Acernese}, F. and {Ackley}, K. and {Adam}, A. and {Adhicary}, S. and et al.},
        title = "{GWTC-5.0: Observations from the Second Part of the Fourth LIGO-Virgo-KAGRA Observing Run and Updates to the Gravitational-Wave Transient Catalog}",
      journal = {arXiv e-prints},
         year = 2026,
        month = may,
          eid = {arXiv:2605.27225},
        pages = {arXiv:2605.27225},
          doi = {10.48550/arXiv.2605.27225},
archivePrefix = {arXiv},
       eprint = {2605.27225},
 primaryClass = {gr-qc},
       adsurl = {https://ui.adsabs.harvard.edu/abs/2026arXiv260527225T}
}

@ARTICLE{2026ApJ..1004L..22A,
       author = {{Abac}, A.~G. and {Abouelfettouh}, I. and {Acernese}, F. and {Ackley}, K. and {Adamcewicz}, C. and {Adhicary}, S. and {Adhikari}, D. and {Adhikari}, N. and {Adhikari}, R.~X. and {Adkins}, V.~K. and et al.},
        title = "{GWTC-4.0: Updating the Gravitational-wave Transient Catalog with Observations from the First Part of the Fourth LIGO─Virgo─KAGRA Observing Run}",
      journal = {\apjl},
         year = 2026,
        month = jun,
       volume = {1004},
       number = {2},
          eid = {L22},
        pages = {L22},
          doi = {10.3847/2041-8213/ae2c74},
       adsurl = {https://ui.adsabs.harvard.edu/abs/2026ApJ..1004L..22A}
}

@ARTICLE{2023PhRvX..13d1039A,
       author = {{Abbott}, R. and {Abbott}, T.~D. and {Acernese}, F. and {Ackley}, K. and {Adams}, C. and {Adhikari}, N. and {Adhikari}, R.~X. and {Adya}, V.~B. and {Affeldt}, C. and {Agarwal}, D. and et al.},
        title = "{GWTC-3: Compact Binary Coalescences Observed by LIGO and Virgo during the Second Part of the Third Observing Run}",
      journal = {Physical Review X},
         year = 2023,
        month = oct,
       volume = {13},
       number = {4},
          eid = {041039},
        pages = {041039},
          doi = {10.1103/PhysRevX.13.041039},
archivePrefix = {arXiv},
       eprint = {2111.03606},
 primaryClass = {gr-qc},
       adsurl = {https://ui.adsabs.harvard.edu/abs/2023PhRvX..13d1039A}
}

@ARTICLE{2024PhRvD.109b2001A,
       author = {{Abbott}, R. and {Abbott}, T.~D. and {Acernese}, F. and {Ackley}, K. and {Adams}, C. and {Adhikari}, N. and {Adhikari}, R.~X. and {Adya}, V.~B. and {Affeldt}, C. and {Agarwal}, D. and et al.},
        title = "{GWTC-2.1: Deep extended catalog of compact binary coalescences observed by LIGO and Virgo during the first half of the third observing run}",
      journal = {\prd},
         year = 2024,
        month = jan,
       volume = {109},
       number = {2},
          eid = {022001},
        pages = {022001},
          doi = {10.1103/PhysRevD.109.022001},
archivePrefix = {arXiv},
       eprint = {2108.01045},
 primaryClass = {gr-qc},
       adsurl = {https://ui.adsabs.harvard.edu/abs/2024PhRvD.109b2001A}
}

@ARTICLE{2026arXiv260527226T,
       author = {{The LIGO Scientific Collaboration} and {the Virgo Collaboration} and {the KAGRA Collaboration} and {Abac}, A.~G. and {Abe}, A. and {Abouelfettouh}, I. and {Acernese}, F. and {Ackley}, K. and {Adam}, A. and {Adhicary}, S. and et al.},
        title = "{GWTC-5.0: Population Properties of Merging Compact Binaries}",
      journal = {arXiv e-prints},
         year = 2026,
        month = may,
          eid = {arXiv:2605.27226},
        pages = {arXiv:2605.27226},
          doi = {10.48550/arXiv.2605.27226},
archivePrefix = {arXiv},
       eprint = {2605.27226},
 primaryClass = {astro-ph.HE},
       adsurl = {https://ui.adsabs.harvard.edu/abs/2026arXiv260527226T}
}

@ARTICLE{2025arXiv251105316T,
       author = {{Tong}, Hui and {Callister}, Thomas A. and {Fishbach}, Maya and {Thrane}, Eric and {Antonini}, Fabio and {Stevenson}, Simon and {Romero-Shaw}, Isobel M. and {Dosopoulou}, Fani},
        title = "{A subpopulation of low-mass, spinning black holes: signatures of dynamical assembly}",
      journal = {arXiv e-prints},
         year = 2025,
        month = nov,
          eid = {arXiv:2511.05316},
        pages = {arXiv:2511.05316},
          doi = {10.48550/arXiv.2511.05316},
archivePrefix = {arXiv},
       eprint = {2511.05316},
 primaryClass = {astro-ph.HE},
       adsurl = {https://ui.adsabs.harvard.edu/abs/2025arXiv251105316T}
}

@ARTICLE{2026PhRvL.137b1403B,
       author = {{Banagiri}, Sharan and {Thrane}, Eric and {Lasky}, Paul D.},
        title = "{Evidence for Three Subpopulations of Merging Binary Black Holes at Different Primary Masses}",
      journal = {\prl},
         year = 2026,
        month = jul,
       volume = {137},
       number = {2},
          eid = {021403},
        pages = {021403},
          doi = {10.1103/blyb-lqv6},
archivePrefix = {arXiv},
       eprint = {2509.15646},
 primaryClass = {astro-ph.HE},
       adsurl = {https://ui.adsabs.harvard.edu/abs/2026PhRvL.137b1403B}
}

@ARTICLE{2022ApJ...941L..39W,
       author = {{Wang}, Yuan-Zhu and {Li}, Yin-Jie and {Vink}, Jorick S. and {Fan}, Yi-Zhong and {Tang}, Shao-Peng and {Qin}, Ying and {Wei}, Da-Ming},
        title = "{Potential Subpopulations and Assembling Tendency of the Merging Black Holes}",
      journal = {\apjl},
         year = 2022,
        month = dec,
       volume = {941},
       number = {2},
          eid = {L39},
        pages = {L39},
          doi = {10.3847/2041-8213/aca89f},
archivePrefix = {arXiv},
       eprint = {2208.11871},
 primaryClass = {astro-ph.HE},
       adsurl = {https://ui.adsabs.harvard.edu/abs/2022ApJ...941L..39W}
}

@ARTICLE{2026NatAs.tmp..111A,
       author = {{Antonini}, Fabio and {Romero-Shaw}, Isobel M. and {Callister}, Thomas and {Dosopoulou}, Fani and {Chattopadhyay}, Debatri and {Ginat}, Yonadav Barry and {Gieles}, Mark and {Mapelli}, Michela},
        title = "{Gravitational-wave constraints on the pair-instability mass gap and nuclear burning in massive stars}",
      journal = {Nature Astronomy},
         year = 2026,
        month = may,
          doi = {10.1038/s41550-026-02847-0},
archivePrefix = {arXiv},
       eprint = {2509.04637},
 primaryClass = {astro-ph.HE},
       adsurl = {https://ui.adsabs.harvard.edu/abs/2026NatAs.tmp..111A}
}

@ARTICLE{2025ApJ...993L..25A,
       author = {{Abac}, A.~G. and {Abouelfettouh}, I. and {Acernese}, F. and {Ackley}, K. and {Adamcewicz}, C. and {Adhicary}, S. and {Adhikari}, D. and {Adhikari}, N. and {Adhikari}, R.~X. and {Adkins}, V.~K. and et al.},
        title = "{GW231123: A Binary Black Hole Merger with Total Mass 190─265 M$_{{\ensuremath{\odot}}}$}",
      journal = {\apjl},
         year = 2025,
        month = nov,
       volume = {993},
       number = {1},
          eid = {L25},
        pages = {L25},
          doi = {10.3847/2041-8213/ae0c9c},
archivePrefix = {arXiv},
       eprint = {2507.08219},
 primaryClass = {astro-ph.HE},
       adsurl = {https://ui.adsabs.harvard.edu/abs/2025ApJ...993L..25A}
}

@ARTICLE{2022LRR....25....1M,
       author = {{Mandel}, Ilya and {Broekgaarden}, Floor S.},
        title = "{Rates of compact object coalescences}",
      journal = {Living Reviews in Relativity},
         year = 2022,
        month = dec,
       volume = {25},
       number = {1},
          eid = {1},
        pages = {1},
          doi = {10.1007/s41114-021-00034-3},
archivePrefix = {arXiv},
       eprint = {2107.14239},
 primaryClass = {astro-ph.HE},
       adsurl = {https://ui.adsabs.harvard.edu/abs/2022LRR....25....1M}
}

@ARTICLE{2020FrASS...7...38M,
       author = {{Mapelli}, Michela},
        title = "{Binary black hole mergers: formation and populations}",
      journal = {Frontiers in Astronomy and Space Sciences},
         year = 2020,
        month = jul,
       volume = {7},
          eid = {38},
        pages = {38},
          doi = {10.3389/fspas.2020.00038},
archivePrefix = {arXiv},
       eprint = {2105.12455},
 primaryClass = {astro-ph.HE},
       adsurl = {https://ui.adsabs.harvard.edu/abs/2020FrASS...7...38M}
}

@ARTICLE{2021NatAs...5..749G,
       author = {{Gerosa}, Davide and {Fishbach}, Maya},
        title = "{Hierarchical mergers of stellar-mass black holes and their gravitational-wave signatures}",
      journal = {Nature Astronomy},
         year = 2021,
        month = jul,
       volume = {5},
        pages = {749-760},
          doi = {10.1038/s41550-021-01398-w},
archivePrefix = {arXiv},
       eprint = {2105.03439},
 primaryClass = {astro-ph.HE},
       adsurl = {https://ui.adsabs.harvard.edu/abs/2021NatAs...5..749G}
}

@ARTICLE{2022PhR...955....1M,
       author = {{Mandel}, Ilya and {Farmer}, Alison},
        title = "{Merging stellar-mass binary black holes}",
      journal = {\physrep},
         year = 2022,
        month = apr,
       volume = {955},
        pages = {1-24},
          doi = {10.1016/j.physrep.2022.01.003},
archivePrefix = {arXiv},
       eprint = {1806.05820},
 primaryClass = {astro-ph.HE},
       adsurl = {https://ui.adsabs.harvard.edu/abs/2022PhR...955....1M}
}

@ARTICLE{2022ApJ...925...69B,
       author = {{Belczynski}, K. and {Romagnolo}, A. and {Olejak}, A. and {Klencki}, J. and {Chattopadhyay}, D. and {Stevenson}, S. and {Coleman Miller}, M. and {Lasota}, J.-P. and {Crowther}, Paul A.},
        title = "{The Uncertain Future of Massive Binaries Obscures the Origin of LIGO/Virgo Sources}",
      journal = {\apj},
         year = 2022,
        month = jan,
       volume = {925},
       number = {1},
          eid = {69},
        pages = {69},
          doi = {10.3847/1538-4357/ac375a},
archivePrefix = {arXiv},
       eprint = {2108.10885},
 primaryClass = {astro-ph.HE},
       adsurl = {https://ui.adsabs.harvard.edu/abs/2022ApJ...925...69B}
}

@ARTICLE{2017PhRvD..95l4046G,
       author = {{Gerosa}, Davide and {Berti}, Emanuele},
        title = "{Are merging black holes born from stellar collapse or previous mergers?}",
      journal = {\prd},
         year = 2017,
        month = jun,
       volume = {95},
       number = {12},
          eid = {124046},
        pages = {124046},
          doi = {10.1103/PhysRevD.95.124046},
archivePrefix = {arXiv},
       eprint = {1703.06223},
 primaryClass = {gr-qc},
       adsurl = {https://ui.adsabs.harvard.edu/abs/2017PhRvD..95l4046G}
}

@ARTICLE{2020ApJS..247...48K,
       author = {{Kremer}, Kyle and {Ye}, Claire S. and {Rui}, Nicholas Z. and {Weatherford}, Newlin C. and {Chatterjee}, Sourav and {Fragione}, Giacomo and {Rodriguez}, Carl L. and {Spera}, Mario and {Rasio}, Frederic A.},
        title = "{Modeling Dense Star Clusters in the Milky Way and Beyond with the CMC Cluster Catalog}",
      journal = {\apjs},
         year = 2020,
        month = apr,
       volume = {247},
       number = {2},
          eid = {48},
        pages = {48},
          doi = {10.3847/1538-4365/ab7919},
archivePrefix = {arXiv},
       eprint = {1911.00018},
 primaryClass = {astro-ph.HE},
       adsurl = {https://ui.adsabs.harvard.edu/abs/2020ApJS..247...48K}
}

@ARTICLE{2016PhRvD..93h4029R,
       author = {{Rodriguez}, Carl L. and {Chatterjee}, Sourav and {Rasio}, Frederic A.},
        title = "{Binary black hole mergers from globular clusters: Masses, merger rates, and the impact of stellar evolution}",
      journal = {\prd},
         year = 2016,
        month = apr,
       volume = {93},
       number = {8},
          eid = {084029},
        pages = {084029},
          doi = {10.1103/PhysRevD.93.084029},
archivePrefix = {arXiv},
       eprint = {1602.02444},
 primaryClass = {astro-ph.HE},
       adsurl = {https://ui.adsabs.harvard.edu/abs/2016PhRvD..93h4029R}
}

@ARTICLE{2020PhRvL.125j1102A,
       author = {{Abbott}, R. and {Abbott}, T.~D. and {Abraham}, S. and {Acernese}, F. and {Ackley}, K. and {Adams}, C. and {Adhikari}, R.~X. and {Adya}, V.~B. and {Affeldt}, C. and {Agathos}, M. and et al.},
        title = "{GW190521: A Binary Black Hole Merger with a Total Mass of 150  M{\ensuremath{\odot}}}",
      journal = {\prl},
         year = 2020,
        month = sep,
       volume = {125},
       number = {10},
          eid = {101102},
        pages = {101102},
          doi = {10.1103/PhysRevLett.125.101102},
archivePrefix = {arXiv},
       eprint = {2009.01075},
 primaryClass = {gr-qc},
       adsurl = {https://ui.adsabs.harvard.edu/abs/2020PhRvL.125j1102A}
}

@ARTICLE{2021ApJ...913...42W,
       author = {{Wang}, Yuan-Zhu and {Tang}, Shao-Peng and {Liang}, Yun-Feng and {Han}, Ming-Zhe and {Li}, Xiang and {Jin}, Zhi-Ping and {Fan}, Yi-Zhong and {Wei}, Da-Ming},
        title = "{Black Hole Mass Function of Coalescing Binary Black Hole Systems: Is there a Pulsational Pair-instability Mass Cutoff?}",
      journal = {\apj},
         year = 2021,
        month = may,
       volume = {913},
       number = {1},
          eid = {42},
        pages = {42},
          doi = {10.3847/1538-4357/abf5df},
archivePrefix = {arXiv},
       eprint = {2104.02566},
 primaryClass = {astro-ph.HE},
       adsurl = {https://ui.adsabs.harvard.edu/abs/2021ApJ...913...42W}
}

@ARTICLE{2021ApJ...916L..16B,
       author = {{Baxter}, Eric J. and {Croon}, Djuna and {McDermott}, Samuel D. and {Sakstein}, Jeremy},
        title = "{Find the Gap: Black Hole Population Analysis with an Astrophysically Motivated Mass Function}",
      journal = {\apjl},
         year = 2021,
        month = aug,
       volume = {916},
       number = {2},
          eid = {L16},
        pages = {L16},
          doi = {10.3847/2041-8213/ac11fc},
archivePrefix = {arXiv},
       eprint = {2104.02685},
 primaryClass = {astro-ph.CO},
       adsurl = {https://ui.adsabs.harvard.edu/abs/2021ApJ...916L..16B}
}

@ARTICLE{2026Natur.652..874T,
       author = {{Tong}, Hui and {Fishbach}, Maya and {Thrane}, Eric and {Mould}, Matthew and {Callister}, Thomas A. and {Farah}, Amanda M. and {Guttman}, Nir and {Banagiri}, Sharan and {Beltran-Martinez}, Daniel and {Farr}, Ben and et al.},
        title = "{Evidence of the pair-instability gap from black-hole masses}",
      journal = {\nat},
         year = 2026,
        month = apr,
       volume = {652},
       number = {8111},
        pages = {874-877},
          doi = {10.1038/s41586-026-10359-0},
archivePrefix = {arXiv},
       eprint = {2509.04151},
 primaryClass = {astro-ph.HE},
       adsurl = {https://ui.adsabs.harvard.edu/abs/2026Natur.652..874T}
}

@ARTICLE{2026ApJ...998L..20R,
       author = {{Ray}, Anarya and {Kalogera}, Vicky},
        title = "{Reexamining Evidence of a Pair-instability Mass Gap in the Binary Black Hole Population}",
      journal = {\apjl},
         year = 2026,
        month = feb,
       volume = {998},
       number = {1},
          eid = {L20},
        pages = {L20},
          doi = {10.3847/2041-8213/ae374d},
archivePrefix = {arXiv},
       eprint = {2510.18867},
 primaryClass = {astro-ph.HE},
       adsurl = {https://ui.adsabs.harvard.edu/abs/2026ApJ...998L..20R}
}

@ARTICLE{2024PhRvL.133e1401L,
       author = {{Li}, Yin-Jie and {Wang}, Yuan-Zhu and {Tang}, Shao-Peng and {Fan}, Yi-Zhong},
        title = "{Resolving the Stellar-Collapse and Hierarchical-Merger Origins of the Coalescing Black Holes}",
      journal = {\prl},
         year = 2024,
        month = aug,
       volume = {133},
       number = {5},
          eid = {051401},
        pages = {051401},
          doi = {10.1103/PhysRevLett.133.051401},
archivePrefix = {arXiv},
       eprint = {2303.02973},
 primaryClass = {astro-ph.HE},
       adsurl = {https://ui.adsabs.harvard.edu/abs/2024PhRvL.133e1401L}
}

@ARTICLE{2025arXiv250909123A,
       author = {{Afroz}, Samsuzzaman and {Mukherjee}, Suvodip},
        title = "{Binary Black Hole Phase Space Discovers the Signature of Pair Instability Supernovae Mass Gap}",
      journal = {arXiv e-prints},
         year = 2025,
        month = sep,
          eid = {arXiv:2509.09123},
        pages = {arXiv:2509.09123},
          doi = {10.48550/arXiv.2509.09123},
archivePrefix = {arXiv},
       eprint = {2509.09123},
 primaryClass = {astro-ph.HE},
       adsurl = {https://ui.adsabs.harvard.edu/abs/2025arXiv250909123A}
}

@ARTICLE{2024ApJ...975...54G,
       author = {{Guo}, Wei-Hua and {Li}, Yin-Jie and {Wang}, Yuan-Zhu and {Shao}, Yong and {Wu}, Shi-Chao and {Zhu}, Tao and {Fan}, Yi-Zhong},
        title = "{The Heavier the Faster: A Subpopulation of Heavy, Rapidly Spinning and Quickly Evolving Binary Black Holes}",
      journal = {\apj},
         year = 2024,
        month = nov,
       volume = {975},
       number = {1},
          eid = {54},
        pages = {54},
          doi = {10.3847/1538-4357/ad758a},
archivePrefix = {arXiv},
       eprint = {2406.03257},
 primaryClass = {astro-ph.HE},
       adsurl = {https://ui.adsabs.harvard.edu/abs/2024ApJ...975...54G}
}

@ARTICLE{2022arXiv220400461E,
       author = {{Essick}, Reed and {Farr}, Will},
        title = "{Precision Requirements for Monte Carlo Sums within Hierarchical Bayesian Inference}",
      journal = {arXiv e-prints},
         year = 2022,
        month = apr,
          eid = {arXiv:2204.00461},
        pages = {arXiv:2204.00461},
          doi = {10.48550/arXiv.2204.00461},
archivePrefix = {arXiv},
       eprint = {2204.00461},
 primaryClass = {astro-ph.IM},
       adsurl = {https://ui.adsabs.harvard.edu/abs/2022arXiv220400461E}
}

@ARTICLE{2025arXiv250211012X,
       author = {{Xin}, Wenyu and {Nomoto}, Ken'ichi and {Zhao}, Gang},
        title = "{The Impact of $^{12}$C($\alpha, \gamma$)$^{16}$O Reaction on the Presupernova Evolution and Supernova Explodability of Massive Stars}",
      journal = {arXiv e-prints},
         year = 2025,
        month = feb,
          eid = {arXiv:2502.11012},
        pages = {arXiv:2502.11012},
          doi = {10.48550/arXiv.2502.11012},
archivePrefix = {arXiv},
       eprint = {2502.11012},
 primaryClass = {astro-ph.SR},
       adsurl = {https://ui.adsabs.harvard.edu/abs/2025arXiv250211012X}
}

@ARTICLE{2023RAA....23a5014X,
       author = {{Xin}, Wenyu and {Nomoto}, Ken'ichi and {Zhao}, Gang and {Zhang}, Xianfei},
        title = "{Mass Distribution of Black Holes with Effects of Convective Carbon Shell Burning on Pair-instability Pulsation and Fe Core Collapse}",
      journal = {Research in Astronomy and Astrophysics},
         year = 2023,
        month = jan,
       volume = {23},
       number = {1},
          eid = {015014},
        pages = {015014},
          doi = {10.1088/1674-4527/aca234},
       adsurl = {https://scixplorer.org/abs/2023RAA....23a5014X}
}

@ARTICLE{2020ApJ...890...43C,
       author = {{Chieffi}, Alessandro and {Limongi}, Marco},
        title = "{The Presupernova Core Mass-Radius Relation of Massive Stars: Understanding Its Formation and Evolution}",
      journal = {\apj},
         year = 2020,
        month = feb,
       volume = {890},
       number = {1},
          eid = {43},
        pages = {43},
          doi = {10.3847/1538-4357/ab6739},
archivePrefix = {arXiv},
       eprint = {1911.08988},
 primaryClass = {astro-ph.SR},
       adsurl = {https://ui.adsabs.harvard.edu/abs/2020ApJ...890...43C}
}

@ARTICLE{2014Sukhbold,
       author = {Sukhbold,T. and Woosley, S. E.},
        title = "{The Compactness of Presupernova Stellar Cores}",
      journal = {\apj},
         year = 2014,
        month = mar,
       volume = {783},
        pages = {834},
          doi = {10.1088/0004-637X/783/1/10},
}
\bibliographystyle{aasjournalv7}

\end{document}